\documentclass[a4paper,11pt]{article}

\pdfoutput=1
\usepackage{jcappub}
\usepackage[T1]{fontenc}
\AddToHookNext{shipout/foreground}{%
  \put(\dimexpr\paperwidth-2cm\relax,-2cm){%
    \makebox[0pt][r]{\normalfont CERN-TH-2026-348}%
  }%
}

\usepackage[left=2cm, right=2cm, top=3cm, bottom=3cm]{geometry}

\usepackage[T1]{fontenc}
\usepackage{multirow}
\usepackage{booktabs}
\usepackage{mathtools}
\usepackage{adjustbox}
\usepackage{array}
\usepackage{caption}
\usepackage{slashed}
\usepackage{mathrsfs}
\usepackage[normalem]{ulem}

\usepackage{mathtools}
\title{
Just a Phase? Dark Energy Transitions in Light of DESI}

\author[a,b]{Seth Koren,}\emailAdd{seth.koren@cern.ch}
\author[c]{Sai Chaitanya 
Tadepalli,}\emailAdd{saictade@iu.edu}
\author[a]{Yuhsin Tsai}\emailAdd{ytsai3@nd.edu}

\affiliation[a]{Department of Physics and Astronomy, University of Notre Dame, USA}
\affiliation[b]{Theoretical Physics Department, CERN, Switzerland}
\affiliation[c]{Department of Physics, Indiana University, USA}

\abstract{Does the observational preference for evolving dark energy imply a period of phantom-like behavior? We investigate whether a rapid phase transition converting a fraction of dark-sector vacuum energy into a redshifting fluid can accommodate this preference while maintaining $w_{\rm eff}\geq-1$ throughout cosmic history. Using CMB, DESI BAO, and three Type Ia supernova compilations, we find that the data primarily constrain the net dilution of dark-sector energy, with remarkably little sensitivity to the equation of state of the transition products. The preference for a recent transition is weakly localized  and depends on the supernova compilation, with DES-Dovekie and Union3 favoring $z_{\rm PT}\sim 0.15$ and $0.2$, respectively. Despite their qualitatively different dynamics, transitions to matter and phantom-crossing $w_0w_a$ favor nearly identical epochs of matter--dark-sector equality and subsequent energy dilution across supernova compilations. Phase transitions better accommodate supernova distances, while $w_0w_a$ better accommodates DESI BAO and provides a modestly better overall fit. Much of the observational signature of phantom-crossing $w_0w_a$ can thus be reproduced by a dark sector with entirely non-phantom dynamics.}

\begin{document}

\maketitle
\flushbottom
\section{Introduction}
Recent cosmological observations from DESI, together with Type Ia supernova data, have offered intriguing hints of late-time dark energy dynamics in the last few billion years \cite{DESI:2024mwx,DESI:2025zgx}. Such evolution would be a major departure from the cosmological-constant model, but vacuum dynamics are familiar in the history of the Universe. A dynamic evolution in the dominant vacuum energy component in the early universe has been theorized in processes such as inflation, the QCD transition, and electroweak symmetry breaking. These examples motivate asking whether new vacuum dynamics could emerge as dark energy becomes dominant at late time. In this work, we study one possibility: a late-time phase transition (PT) in a hidden sector.

The DES collaboration reports \cite{DES:2025sig} a preference of $3.2\sigma$ from Dovekie SN + CMB + DESI for a $w_0w_a$ parametrized model \cite{Chevallier:2000qy,Linder:2002et} with a phantom crossing in the recent past. Both this parametrization and proposed microphysical models to effectively realize such late-time dynamical dark energy usually lead to dynamics on the Hubble time scale, often because the dynamics is driven by light scalars. In this work we ask to what extent the observations may alternatively be explained by the conventional phenomenon of a phase transition in a dark sector, which is by comparison rapid on cosmological timescales, never has phantom behavior, and can bring other rich observable signatures. 


Supernovae constrain relative luminosity distances, while BAO measurements constrain cosmological distances and the expansion rate $H(z)$. To infer $w(z)$ from these observations requires assumptions about the microphysical phenomena or the functional form of evolution. As the expansion history depends on an integral of $w(z)$, and distances involve a further integral over $H(z)$, quite different evolution can nonetheless produce similar observables. Some work considering more freedom than the $w_0w_a$ parametrization continue to find a preference for phantom crossing~\cite{DESI:2025fii, Kessler:2026dbi}, but the significance remains sensitive to the datasets and reconstruction method. Other analyses find broad freedom in the allowed histories and only limited statistical discrimination between quite different options~\cite{Ormondroyd:2025iaf, deSouza:2025vdv}. These results motivate direct tests of concrete physical mechanisms with evolution beyond that captured by simple smooth parametrizations.

The possibility of realizing phantom dark energy with $w<-1$ microphysically faces significant theoretical challenges. This requires violation of the Null Energy Condition (NEC), whose averaged version (ANEC) has been proven in unitary, Lorentz-invariant QFTs in Minkowski space \cite{Faulkner:2016mzt,Hartman:2016lgu}. This is an obstruction, not a no-go theorem, but large classes of phenomenological models \cite{Vikman:2004dc,Buniy:2006xf} exhibit the tension between attempted violations of the NEC, and problems with gradient instabilities and ghosts, or fundamental principles \cite{Adams:2006sv}. Even temporary NEC violation can be difficult to accommodate, as a billion years is short cosmologically but extremely long compared to typical microscopic instability timescales.  The ultimate question of whether completely healthy theories can produce the needed $w < -1$ behavior is not yet clear.
An effective inferred phantom behavior for the dark sector due to dark matter-dark energy interactions has a better-grounded microphysical basis \cite{Das:2005yj} and while instabilities could still generally be a problem \cite{Doran:2002bc,Bean:2007ny,Valiviita:2008iv}, stable models are known \cite{Khoury:2025txd,Khoury:2026svx, Liu:2025bss} including technically natural ones \cite{Delaunay:2026fse,Delaunay:2026jto,Bagherian:2026jxz}.

On the other hand, recent PTs have seen relatively little study \cite{Chacko:2004ky,Hall:2005xb,Dutta:2009ix,Pen:2012hn} despite broad particle physics motivation for considering such a possibility. In many well-motivated microphysical theories, the current vacuum is but one in a large landscape, as is highly motivated from the bottom-up by cosmological selection mechanisms to various SM puzzles \cite{Abbott:1984qf,Dvali:2001sm,Kaloper:2022jpv, Dvali:2003br,Graham:2015cka,Dvali:2005zk,Kaloper:2025upu} 
and from the top-down in string theory \cite{Bousso:2000xa,Susskind:2003kw,Douglas:2003um,Taylor:2015xtz}, so late-time transitions to other vacua are well-motivated to consider. In the scenario which we consider in depth, the dark energy of the previously-inferred cosmological constant arises from a metastable potential, and at late times either a smooth second-order PT or a violent first-order PT occurs cosmologically-rapidly and we end up in a new vacuum. The excess energy goes into a fluid with equation of state $w$, and the evolution is
\begin{equation}
\underbrace{\rho_\star}_{\text{metastable}}
\xrightarrow[\;a\geq a_{\rm PT}\;]{}
\underbrace{(1-r_{\rm PT})\,\rho_\star}_{\text{new vacuum, constant}}
+ \ 
\underbrace{
r_{\rm PT}\,\rho_\star
\left(\frac{a_{\rm PT}}{a}\right)^{3(1+w)}
}_{\text{redshifting daughter}}\,,
\label{eq:vacuum-conversion}
\end{equation}
where $\rho_\star = \rho_{\rm DS}(a_{\rm PT})$ the dark sector energy density at earlier times, with $a_{\rm PT}$ the scale factor at which the PT takes place, and $r_{\rm PT}$ is the fraction of vacuum energy released by the PT. This leads to an equation of state of 
\begin{equation}
w_{\rm DS}(a)
=
-1+\Theta(a-a_{\rm PT})\,
\frac{(1+w)\,r_{\rm PT}}
{r_{\rm PT}+(1-r_{\rm PT})
 \left(a/a_{\rm PT}\right)^{3(1+w)}}\,.
\label{eq:w-dark-sector}
\end{equation}
The dark sector equation of state behaves first as a cosmological constant, then jumps up as some vacuum energy is converted to perturbative degrees of freedom, then gradually returns to a constant as these particles dilute away. This type of microphysically-well-motivated behavior is not captured by the typical parameterizations tested against DESI. 

In this work we consider late-time cosmological PTs, including both first- and second-order transitions, that can modify the BAO and SN signals. We focus on cosmologically rapid transitions, which for FOPTs effectively corresponds to taking the limit $\beta/H_\star\rightarrow\infty$.\footnote{Note that this limit does not directly turn a FOPT into a smooth PT, as more precisely this standard limit has $m \gg \beta \gg H_\star$, where $m$ is the mass of the scalar in its false minimum. The PT is cosmologically instantaneous, but not microphysically instantaneous.} Earlier work~\cite{Koren:2025ymq} considered dark FOPTs at redshifts $z\lesssim 0.3$ with $\beta/H_\star\lesssim 500$ and examined Planck constraints on additional CMB anisotropies generated by anisotropic bubble nucleation. CMB anisotropies sourced by the anisotropic stress of colliding bubble walls have also recently been studied \cite{Bottaro:2026nna}. In the limit $\beta/H_\star\to\infty$, both effects become negligible on observationally accessible scales. Consequently, the dominant effect of these PTs on cosmological observables arises from modifications to the expansion history driven by the evolution of the dark-sector energy density. Studying this regime allows us to determine how strongly such PTs are constrained by expansion data and whether they could help explain the observational preference for late-time dynamics. The additional CMB anisotropies associated with bubble nucleation and collisions \cite{Koren:2025ymq,Bottaro:2026nna} complement those common to rapid PTs and provide a way to distinguish between the two possibilities.

To ensure that the study can be applied to more general PT models, we characterize the PTs by their transition epoch and the fraction of dark-sector energy converted into daughter fluids. We consider several possible daughter-fluid components and implement the transitions in \texttt{CLASS}~\cite{Blas:2011rf}, consistently evolving both the background expansion and linear perturbations of the daughter fluids. We use a Markov Chain Monte Carlo (MCMC) analysis to constrain the PT parameters with CMB  temperature and polarization anisotropies, CMB lensing, Type Ia supernovae, and DESI BAO data. The results are compared with $\Lambda$CDM, with $w_0w_a$CDM using the Chevallier–Polarski–Linder (CPL) form $w(a) = w_0 + (1-a)\,w_a$, and with a non-phantom dynamical dark energy (NPDDE) model, which restricts $w_0w_a$CDM to $w(a) \geq -1$ for all $a$ and therefore $w_0 \geq -1$ and $w_a \geq -(1+w_0)$.

Compared with recent studies investigating changes in the cosmological energy-density evolution caused by a sudden PT~\cite{Bai:2026sux} or oscillating quintessence~\cite{Jiang:2026cqh}, our work considers the full set of CMB likelihoods and examines the importance of BAO and SN data in distinguishing PT models from other late-time cosmological scenarios. We also identify which derived parameters of the PT models control the modifications to the expansion history that improve the agreement with data relative to  $\Lambda$CDM cosmology.

We find that the data are primarily sensitive to the fractional decrease in the dark-sector energy density from the end of the PT to the present. The PT and $w_0w_a$CDM models yield similar posteriors for the fractional energy decrease and nearly identical late-time expansion histories at $z\lesssim0.2$. Although both are preferred over $\Lambda$CDM, BAO data favor $w_0w_a$CDM, whereas SN data favor the PT model. We explain the origin of this difference and show why a late-time PT provides an informative, physically motivated alternative to test.

This paper is organized as follows. In Sec.~2, we introduce the PT models and their daughter fluids. In Sec.~3, we describe the datasets used in our analysis and review how they constrain cosmological distances and the expansion history. In Sec.~4, we present the MCMC results, identify the combinations of PT parameters most strongly constrained by the combined CMB+BAO+SN data, and discuss how the PT models provide a competitive fit to the current data, particularly the SN measurements, even relative to $w_0w_a$CDM. Finally, we summarize our findings in Sec.~5.
\section{Model implementation}

\subsection{PT dark energy and effective-fluid implementation in \texttt{CLASS}}
\label{sec:class_background_general}

We consider a spatially flat cosmology in which the dark sector (DS)
undergoes a late-time PT at a redshift
$z_{\rm PT}\lesssim \mathcal{O}(1)$.  Prior to the transition, the entire
dark sector is vacuum-like and therefore behaves as a cosmological
constant, with the equation of state
\begin{equation}
    w_{\rm DS}=-1 .
\end{equation}
At the transition, a fraction $r_{\rm PT}$ of the pre-transition vacuum
energy is converted into a new component with a constant post-transition
equation of state $w$, while the remaining fraction $1-r_{\rm PT}$
continues to behave as a cosmological constant.  We consider several
representative choices for the daughter  in this work, including
\begin{equation}
    w=0,\qquad
    w=\frac{1}{3},\qquad
    w=\frac{2}{3},
\end{equation}
corresponding respectively to matter-like, radiation-like, and more
rapidly redshifting post-transition components. The only restriction we impose is $w\geq 0$.

The transition is parameterized by the scale factor
\begin{equation}
    a_{\rm PT}\equiv \frac{1}{1+z_{\rm PT}},
\end{equation}
and by the conversion fraction
\begin{equation}
    0\leq r_{\rm PT}\leq 1.
\end{equation}
We denote the total dark-sector energy density immediately before the
transition by $\rho_{\rm DS}(a_{\rm PT})$. Post-transition, the residual vacuum component remains constant, whereas the daughter
fluid redshifts according to
\begin{equation}
    \rho_w(a)
    =
    r_{\rm PT}\rho_{\rm DS}(a_{\rm PT})
    \left(\frac{a_{\rm PT}}{a}\right)^{3(1+w)} ,
    \qquad a\geq a_{\rm PT}.
\end{equation}
The total post-transition dark-sector density is therefore given in Eq.~(\ref{eq:vacuum-conversion}),
while its total pressure is
\begin{align}
P_{\rm DS}(a)
=
\rho_{\rm DS}(a_{\rm PT})
\left[
-(1-r_{\rm PT})
+
w\,r_{\rm PT}
\left(\frac{a_{\rm PT}}{a}\right)^{3(1+w)}
\right],
\qquad a\geq a_{\rm PT}.
\label{eq:Pfld_general}
\end{align}
Thus the combined dark sector can equivalently be characterized by the
effective time-dependent equation of state in Eq.~(\ref{eq:w-dark-sector}).
%
Immediately after the transition (at $a\equiv a^+_{\rm PT}$), the effective equation of state is
\begin{equation}
    w_{\rm DS}(a_{\rm PT}^{+})
    =
    -1+(1+w)r_{\rm PT},
\end{equation}
and subsequently evolves back toward $w_{\rm DS}\rightarrow -1$ as the
daughter component redshifts away relative to the residual cosmological
constant.

We modify the publicly-available \texttt{AxiCLASS} Boltzmann code for our analysis~\cite{Smith:2019ihp,Poulin:2018dzj}. To implement the energy density evolution described above, we separate the DS energy into a residual vacuum
energy component, which evolves as the standard cosmological-constant component with an energy density $(1-r_{\rm PT})\rho_{\rm DS}(a^{-}_{\rm PT})$, and the daughter fluid described by a scalar degree of freedom with
an initial energy density $r_{\rm PT}\rho_{\rm DS}(a^{-}_{\rm PT})$. Here $a^{-}_{\rm PT}$ refers to the scale factor right before the PT. 

In our implementation, we work in the synchronous gauge and trigger the PT at a fixed conformal time $\tau_{\rm PT}$, independently of the pre-existing energy-density and metric perturbations. This corresponds to a transition triggered by a clock comoving with the matter. Before the transition, the dark sector has $w=-1$, and we assign it $c_{s}^2=1$, so it carries no density perturbation. The daughter fluid is therefore born with vanishing density and velocity perturbations, $\delta_{d}=0$ and $\theta_{d}=0$, comoving with the CDM in the synchronous gauge. On super-horizon scales, this initial condition is almost adiabatic. Inside the horizon, the daughter is initially unclustered relative to CDM and then falls into the existing gravitational potential wells. For a daughter fluid with $w=0$, the linear solution is $\delta_{d}(a)\approx\delta_{cb}(a)[1-D(a_{\rm PT})/D(a)]$, where $D(a)$ is the linear growth factor of the matter perturbation. Hence, for $z_{\rm PT}\lesssim1$ we expect $\delta_d$ to remain a small fraction of the CDM contrast today. As we show in Sec.~\ref{sec:results}, if the initial daughter-fluid perturbation sourced by the vacuum energy is small and subsequently evolves only through its coupling to metric perturbations, including it or not has a negligible impact on our cosmological analysis. We therefore remain agnostic about the model-dependent mechanism that triggers the PT, and assume that the PT occurs at a uniform conformal time.\footnote{A physical transition could occur on a surface of a constant trigger, such as dark-sector temperature or the amplitude of another  field. These surface choices differ from ours only at the level of the gravitational potential, $|\Phi|\sim10^{-5}$, on the scales we consider.} For consistency, we retain the daughter-fluid energy density perturbation and evolve it with time, as described below.



We use the axion-like scalar field implemented in \texttt{AxiCLASS} to mimic the background energy density and perturbation evolution of the daughter fluid. Initially, the scalar field is frozen via a flat potential. During this phase, the scalar field dynamics is governed by the Klein-Gordon (KG) equation, and the field's energy density behaves like vacuum energy. At $z_{\rm PT}$ when the transition is triggered, \texttt{AxiCLASS} switches to a fluid description with a fixed $w$ to solve the energy density and pressure of the daughter fluid. By varying $z_{\rm PT}$, which sets the transition from KG to a fluid regime, and specifying the equation of state $w\geq0$ of the resulting fluid, we reproduce the energy density evolution of the daughter fluid. This setup closely mimics the rapid conversion of dark sector vacuum energy into the daughter component. In addition, we also  include the usual time-independent CC dark energy component.  
Using the same fluid description of the scalar field in \texttt{AxiCLASS}, we also model the daughter fluid perturbations according to the linear fluid perturbation equations. Unlike homogeneous background evolution which switches from KG to  fluid description at transition, the fluid's linear perturbations are solved entirely via fluid description. Within \texttt{AxiCLASS}, before the transition, when the scalar field is effectively frozen, we assign an effective sound speed squared $c_s^2=1$ to the field and evolve the fluid equations accordingly. At $z_{\rm PT}$, the fluid equation of state transitions continuously yet sharply from $w \approx -1$ to the value of $w$ characterizing the released daughter fluid.

Our fluid treatment of the scalar field captures both the onset and subsequent evolution of the homogeneous expansion history following the PT, as well as the linear perturbations of the daughter fluid. The phenomenological description also applies more generally to scenarios in which an initially frozen scalar field rapidly begins oscillating about a minimum of its potential. Such dynamics may arise following a second-order PT, although a PT is not strictly necessary. Provided that both the onset timescale and the subsequent oscillation period are much shorter than the Hubble time, the homogeneous scalar dynamics can be described by a cycle-averaged fluid, with an approximately constant equation-of-state parameter \(w\) for suitable potentials. Therefore, in contrast to the analysis in~\cite{Jiang:2026cqh}, we focus on this rapid-transition and oscillation regime.

\section{Data and likelihood}

\subsection{Datasets and likelihoods}
Our baseline analysis combines CMB temperature and polarization data, CMB lensing, BAO, and Type~Ia supernovae. For the primary CMB anisotropies, we use the Planck 2018 low-$\ell$ temperature likelihood together with the \textsf{SRoll2} low-$\ell$ polarization likelihood~\cite{Planck:2018lkk,Pagano:2019tci}. At high multipoles, we use the \textsf{CamSpec} TT/TE/EE likelihood based on the Planck PR4 (NPIPE) maps~\cite{Efstathiou:2019mdh,Rosenberg:2022smo}. We vary and marginalize over the standard \textsf{CamSpec} foreground, beam, and calibration nuisance parameters along with the cosmological parameters.

For CMB lensing, we use the ACT DR6 likelihood with the combined ACT--Planck \texttt{actplanck\_baseline} option, up to $L_{\max}=763$. This likelihood constrains the lensing potential power spectrum and helps constrain the integrated growth of structure~\cite{Carron:2022eyg,ACT:2023dou,ACT:2023kun}. We also include DESI DR2 BAO measurements~\cite{DESI:2024uvr,DESI:2024lzq,DESI:2024mwx} and Type~Ia supernova distance moduli from \textsf{PantheonPlus}~\cite{Pan-STARRS1:2017jku,Jones:2017udy}, \textsf{DES-Dovekie}~\cite{DES:2025sig}, and \textsf{Union3}~\cite{Rubin2025Union3}. These supernova samples provide additional low-redshift distance measurements, which help constrain models with evolving dark energy, including $w_0w_a$CDM and dark-sector FOPTs. We use \textsf{PantheonPlus} for our baseline comparisons.

\subsection{Complementarity of CMB, BAO, and supernova distances}
\label{sec:data_complementarity}

The cosmological constraints considered in this work arise from the complementarity of three geometrical probes: the cosmic microwave background (CMB), baryon acoustic oscillations (BAO), and Type-Ia supernovae (SNe). Although all three constrain the cosmic expansion history, they probe different epochs and different combinations of cosmological parameters.

The CMB provides the primary calibration of the early-Universe cosmology, tightly constraining the physical densities $\omega_b \equiv \Omega_b h^2$ and $\omega_{\rm cdm} \equiv \Omega_{\rm cdm} h^2$, as well as the angular scale of the acoustic peaks. These quantities determine the sound horizon at recombination and at the baryon drag epoch, $r_s$ and $r_d$, to high precision, providing a calibrated standard ruler. The CMB alone does not, however, uniquely determine the late-time expansion history: different histories can preserve the observed ratio $\theta_\ast \simeq r_s(z_\ast)/D_M(z_\ast)$ while producing different values of $H_0$ and other late-time parameters.

BAO measurements connect this ruler to the late-time geometry by constraining \[D_M(z)/r_d, \mbox{ and }D_H(z)/r_d = c/(H(z)r_d). \] Once $r_d$ is calibrated by the CMB, BAO provide absolute measurements of the distance and expansion scales at discrete redshifts, breaking much of the CMB geometrical degeneracy. In $\Lambda$CDM, where the low-redshift expansion history is fully specified by $H_0$ and $\Omega_m$, this combination yields tight, correlated constraints on both parameters. In more general dark-energy models, however, additional freedom in $E(z)=H(z)/H_0$ allows different combinations of $H_0$, $\Omega_m$, and dark-energy parameters to reproduce similar observables, broadening or shifting the inferred values.

Type-Ia supernovae complement BAO by densely sampling the integrated expansion history across a wide range of low and intermediate redshifts via the distance modulus $\mu(z) = 5\log_{10}[D_L(z)/10\,\mathrm{pc}]$. Since the absolute SN magnitude is degenerate with the overall distance scale, SNe do not directly constrain $H_0$; their strength lies instead in precisely measuring the relative distance--redshift relation, restricting the redshift dependence of the expansion history in a way that BAO alone cannot.

The roles of the three probes may therefore be summarized as:
\begin{equation}
\begin{split}
    {\rm CMB}:&\quad \text{early-Universe physics, physical densities, and calibration of } r_d,\\
    {\rm BAO}:&\quad \text{absolute late-time geometric anchors through } D_M/r_d,\ D_H/r_d \text{ and } D_V/r_d,\\
    {\rm SNe}:&\quad \text{dense relative constraints on the low-redshift distance--redshift relation}.
\end{split}
\end{equation}
In $\Lambda$CDM these measurements largely reinforce a tightly specified expansion history. In more general dark-energy models their complementarity becomes especially important, with the CMB calibrating the early-time ruler, BAO anchoring the absolute late-time geometry, and SNe restricting the additional freedom in the expansion history's redshift dependence.

\subsection{Parameter sampling}
We use \textsf{Cobaya} to run Markov-chain Monte Carlo (MCMC) analyses, jointly fitting the CMB, BAO, Type~Ia supernova likelihoods~\cite{Torrado:2020dgo}. Each run uses four independent chains, initialized with a precomputed covariance matrix. We check that the chains have converged and use \textsf{GetDist} to calculate the final constraints~\cite{lewis_getdist_2025}.

We take a spatially flat $\Lambda$CDM model as our fiducial cosmology, with massless neutrinos and a cosmological constant $\Lambda$. This model has six free parameters $\{\omega_{b},~\omega_{\rm cdm},~\tau_{\rm reio},~\theta_{s,100},~A_{\rm s},~n_{\rm s}\}$, which we sample within our MCMC analysis. When extending to a dynamical dark energy equation of state, we  additionally sample $w_0$ and $w_a$. For the  $w_0w_a$CDM model, we adopt uniform priors $w_0\in[-3,1]$ and $w_a\in[-3,2]$. For the NPDDE model, we impose the additional constraints $w_0+w_a\geq-1$ and $w_0\geq-1$, ensuring the equation of state never crosses the phantom divide. For the PT models, we additionally sample the transition redshift $z_{\rm PT}$ and the fractional energy injection $r_{\rm PT}$, both drawn from uniform priors over $[0,1]$. We evaluate CMB anisotropy and matter power spectra using \textsf{CLASS}.

\section{Results}
\label{sec:results}

\subsection{Constraints on the phase-transition parameters}
\label{sec:results_fopt_constraints}

We begin by examining the parameters describing the late-time phase
transition. The transition is specified by its redshift $z_{\rm PT}$
and by the fraction $r_{\rm PT}$ of the pre-transition vacuum energy
converted into a daughter fluid with equation of state $w$. 

\begin{figure}[t]
    \centering
    \includegraphics[width=0.5\linewidth]{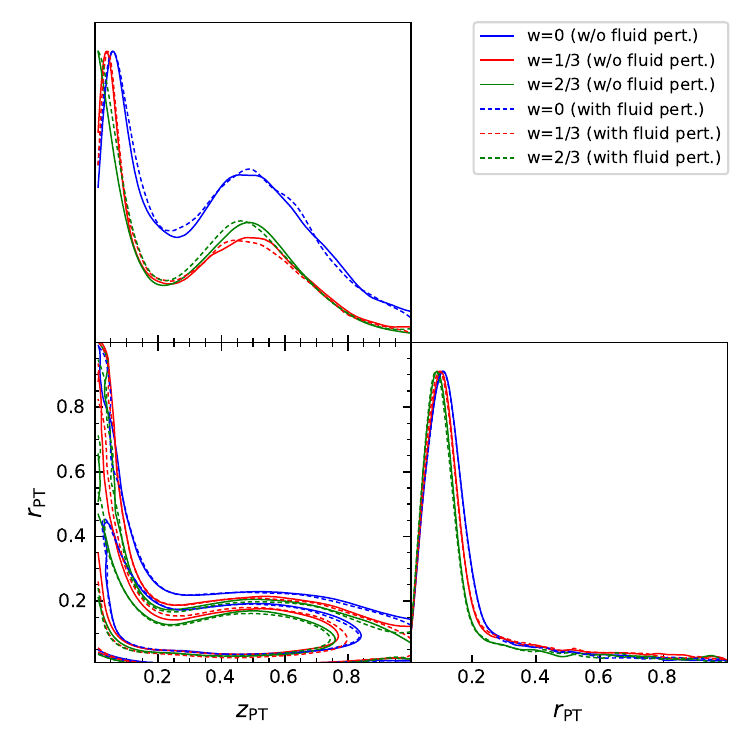}~
    \includegraphics[width=0.5\linewidth]{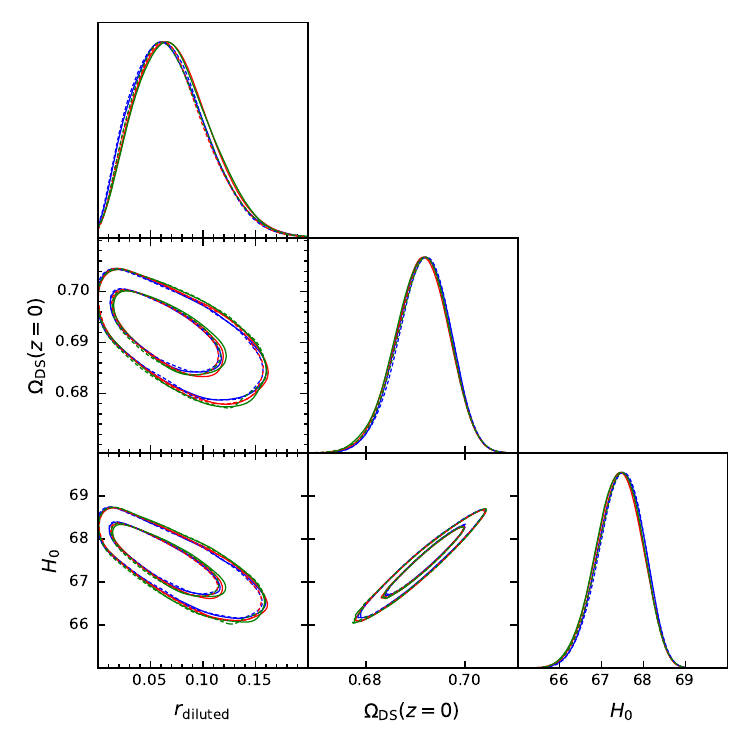}
    \caption{
    Constraints on the late-time FOPT dark-energy model for daughter
    fluids with $w=0$ (blue), $w=1/3$ (red), and $w=2/3$ (green).
    Solid and dashed curves denote analyses without and with
    daughter-fluid perturbations, respectively.
    \textit{Left:} Posterior distributions in the native
    phase-transition parameters $(z_{\rm PT},r_{\rm PT})$.
    \textit{Right:} Constraints on the net diluted fraction
    $r_{\rm diluted}$, the present-day total dark-sector density
    $\Omega_{\rm DS}(0)$, and $H_0$. Despite the visibly
    $w$-dependent contours in the $(z_{\rm PT},r_{\rm PT})$ plane, the
    three daughter-fluid models yield nearly identical posteriors in
    these derived quantities. The close agreement between solid and
    dashed contours shows that the constraints are largely insensitive
    to the inclusion of daughter-fluid perturbations.
    }  \label{fig:fopt_constraints}
\end{figure}

The left panel of Fig.~\ref{fig:fopt_constraints} shows the posterior distributions in $(z_{\rm PT},r_{\rm PT})$, including the Pantheon+ SN sample together with our baseline CMB and BAO likelihoods. We compare daughter-fluid equations of state $w=0$, $1/3$, and $2/3$, both with (dashed) and without (solid) daughter-fluid perturbations. The boundary of the posterior contours show an extended degeneracy between $z_{\rm PT}$ and $r_{\rm PT}$. A transition closer to the present epoch ($z_{\rm PT}\sim 0$) leaves less time for the daughter fluid to redshift away, so a larger converted fraction ($r_{\rm PT}\lesssim1$) can produce a similar present-day dark-sector density. Since the redshift of daughter fluid energy density depends on $w$, the $(z_{\rm PT},r_{\rm PT})$ contours also differ for different choices of $w$.

The solid contours in Fig.~\ref{fig:fopt_constraints} omit daughter-fluid perturbations; the dashed contours include perturbations that are initially zero and subsequently sourced by metric perturbations. Their close agreement indicates that the constraints shown here are primarily driven by the background expansion history and are insensitive to the small daughter perturbations that only started to grow after the transition, $z_{\rm PT}\leq 1$. We nevertheless retain the perturbations in our full implementation for a self-consistent treatment of the cosmological model. 

Although $(z_{\rm PT},r_{\rm PT})$ parameters specify the model-dependent energy transition property, they do not directly quantify the net change in the dark-sector energy density between the transition epoch and today. It is therefore useful to also define a ratio
\begin{equation}
    r_{\rm diluted}
    \equiv
    1-\frac{\rho_{\rm DS}(0)}{\rho_{\rm DS}(a_{\rm PT})}
    =
    r_{\rm PT}
    \left[1-(1+z_{\rm PT})^{-3(1+w)}\right]\,,
    \label{eq:rdil_results}
\end{equation}
which gives the fraction of the pre-transition dark-sector energy density that has been diluted by today.

Interestingly, when we show the posterior distributions of $r_{\rm diluted}$, together with the present-day dark sector energy density and the Hubble constant, as in the right panel of Fig.~\ref{fig:fopt_constraints}, the results are nearly identical for different choices of $w$. This suggests that the combined CMB, BAO, and Pantheon+ SN data constrain these derived quantities more directly than the individual model parameters. As we explain below, the inclusion of SN data is important for this $w$-independence, as it helps constrain the late-time expansion history. Once it is sufficiently well constrained, the BAO measurements primarily determine $r_{\rm diluted}$, largely independently of the redshift evolution of the daughter fluid. In contrast, Fig.~\ref{fig:fopt_constraints_noSN} in App.~\ref{app:w-comparison} shows that with CMB+BAO data alone, the additional freedom in the non-$\Lambda$ dark-energy sector model leaves the posterior distributions of cosmological parameters noticeably dependent on $w$.\footnote{The same parameter degeneracy is familiar from analyses of $w_0w_a$CDM dark energy without SN data.} 

To understand why BAO measurements constrain $r_{\rm diluted}$ largely independently of the redshift evolution of the daughter fluid, it is useful to examine how this quantity enters the radial and transverse comoving distances, $D_H$ and $D_M$. Defining $n\equiv3(1+w)$ to shorten the notation, we can relate the transition parameters via the expression
\begin{equation}
    r_{\rm PT}
    =
    \frac{r_{\rm diluted}}{1-(1+z_{\rm PT})^{-n}}\,.
    \label{eq:rpt_fixed_f}
\end{equation}
From the definition of $r_{\rm diluted}$, the dark-sector density relative to its present value is
\begin{equation}
\frac{\rho_{\rm DS}(z)}{\rho_{\rm DS}(0)}
=
\begin{cases}
\displaystyle
1+
\frac{r_{\rm diluted}\left[(1+z)^n-1\right]}{(1-r_{\rm diluted})\big[(1+z_{\rm PT})^n-1\big]}\,
,
& 0\leq z<z_{\rm PT}\,,\\[8pt]
\displaystyle
\left(1-r_{\rm diluted}\right)^{-1}\,,
& z\geq z_{\rm PT}\,.
\end{cases}
\label{eq:rho_ratio_fixed_f}
\end{equation}
The CMB, BAO, and SN data tightly constrain $\Omega_{{\rm DS}}(0)$, $H_0$, and $\Omega_m(0)$, thereby fixing $\rho_{\rm DS}(0)$. Consequently, for a fixed $\rho_{\rm DS}(0)$, the expansion history at $z>z_{\rm PT}$ depends only on $r_{\rm diluted}$, and is independent of $w$ and $z_{\rm PT}$. 
Since the DESI measurements of $D_H(z_*)=c/H(z_*)$ primarily probe redshifts $z_*\gtrsim 0.9$, while the 1D posterior of $z_{\rm PT}$ is concentrated below $z_{\rm PT}\lesssim 0.8$, most measurements probe the regime $z_*>z_{\rm PT}$. Consequently, they primarily constrain $r_{\rm diluted}$ and are largely insensitive to $w$.


Unlike $D_H(z_*)$, the transverse comoving distance,
\begin{equation}
    D_M(z_*)=c\int_0^{z_*}\frac{dz}{H(z)},
\end{equation}
integrates over the entire expansion history from $z_*$ to today, making it sensitive to the expansion rate for $z<z_{\rm PT}$. However, in the limit of both $r_{\rm diluted},\,z_{\rm PT}\ll1$, we have 
\begin{equation}
\frac{\rho_{\rm DS}(z)}{\rho_{\rm DS}(0)}-1
\simeq
r_{\rm diluted}\frac{z}{z_{\rm PT}}
\left[
1+\frac{n-1}{2}(z-z_{\rm PT})+\cdots
\right]\,,\quad 0\leq z<z_{\rm PT}\,.
\label{eq:rho_ratio_small_z}
\end{equation}
The PT ends up changing the transverse distance by 
\begin{equation}
\frac{\Delta D_M(z_*)}{D_M(z_*)_{\rm no\,PT}}
\simeq
-\frac{\Omega_{\rm DS}(0)}{2I_\Lambda(z_*)}\,r_{\rm diluted}
\left[
J_\Lambda(z_*)-\frac{z_{\rm PT}}{2}+\frac{3\,\Omega_m}{4} z_{\rm PT}^2
+\frac{1-n}{12}z_{\rm PT}^2
\right]
+O(z_{\rm PT}^3,r_{\rm diluted}^2)\,.
\label{eq:dm_small_f_low_z}
\end{equation}
Here
\begin{equation}
I_\Lambda(z_*)\equiv
    \int_0^{z_*}\frac{dz}{E_\Lambda(z)}\,,\quad J_\Lambda(z_*)\equiv
    \int_0^{z_*}\frac{dz}{E_\Lambda^3(z)}\,,\quad E_\Lambda^2(z)
=
\Omega_m(1+z)^3+\Omega_{\rm DS}(0)\,,
\label{eq:dm_linear_response}
\end{equation}
are quantities independent of the daughter redshift. DESI measures the comoving distance over the redshift range $z_*\simeq 0.5-3$, corresponding to $I_\Lambda(z_*)\simeq 0.4-1.5$ and $J_\Lambda(z_*)\simeq 0.3-0.6$. For a percent-level precision of the distance measurement~\cite {DESI:2025zgx}, and the terms in the square brackets are of $\mathcal{O}(0.1)$, we do expect 
$r_{\rm diluted}$ to be constrained to the $\mathcal{O}(10\%)$ level according to Eq.~(\ref{eq:dm_small_f_low_z}) as shown in Fig.~\ref{fig:fopt_constraints}. The contribution from the daughter fluid's equation of state, represented by the last term in the square brackets, remains subdominant and produces a correction of less than $\mathcal{O}(10\%)$ to $\Delta D_M(z_*)$ for $z_{\rm PT}\lesssim 0.7$. This explains why the combined CMB+BAO+SN data primarily constrain $r_{\rm diluted}$ and are relatively insensitive to $w$.

\begin{figure}[t!]
    \centering
    \includegraphics[width=0.7\linewidth]{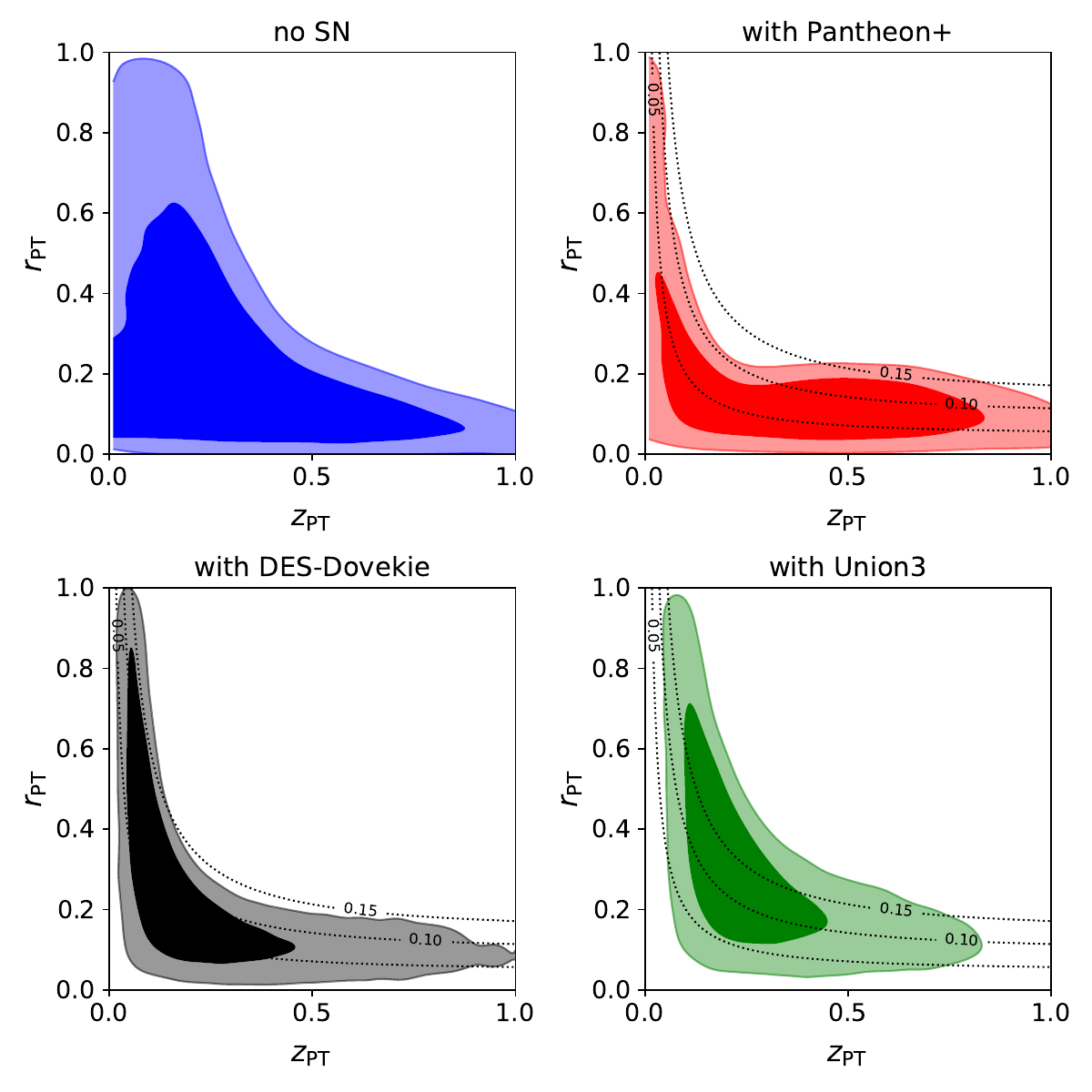}
    \caption{
    Constraints in the $(z_{\rm PT},r_{\rm PT})$ plane, with dark and
    light regions denoting the 68\% and 95\% credible regions for the
    matter-transition model ($w=0$). The panels show Planck+DESI alone
    and after adding Pantheon+, DES-Dovekie, or Union3 supernovae. The dotted curves show contours of constant $r_{\rm diluted}$, labeled by their value, at $r_{\rm diluted}=0.05,\,0.10,\,0.15$.
    }
    \label{fig:zpt_rpt_SN}
\end{figure}

The fact that $D_H$ and $D_M$ can approximately be solely determined by $r_{\rm diluted}$ also implies that the full posterior shape in $(z_{\rm PT},r_{\rm PT})$ could be determined by the constant-$r_{\rm diluted}$ curves. At small $z_{\rm PT}$, Eq.~\eqref{eq:rpt_fixed_f} becomes
\begin{equation}\label{eq.rPT}
    r_{\rm diluted}
    \simeq 3(1+w)r_{\rm PT}z_{\rm PT}\,,
    \qquad
    r_{\rm PT}
    \simeq
    \frac{r_{\rm diluted}}{3(1+w)z_{\rm PT}}\,,
\end{equation}
In Fig.~\ref{fig:zpt_rpt_SN}, we show the four posterior distributions of $(z_{\rm PT},r_{\rm PT})$, obtained using the same Planck+DESI baseline, assuming $w=0$, with and without supernova data. The marginalized constraints on $(z_{\rm PT}, r_{\rm PT})$ are summarized in Tab.~\ref{tab:zpt_rpt_constraints}, where we report posterior medians with
shortest (highest posterior density, HPD) 95\% credible intervals, or
one-sided 95\% upper limits when the shortest interval extends to the
physical boundary at zero. In the panels including SN data, we also show contours of constant $r_{\rm diluted}=0.05,\,0.10$, and $0.15$, with the latter two approximately corresponding to the maximum $1\sigma$ and $2\sigma$ values in Fig.~\ref{fig:fopt_constraints}, respectively. For the Fig.~\ref{fig:zpt_rpt_SN} plots with SN data to better fix $H_0$, $\Omega_m$ and $\Omega_{\rm DS}(0)$, the constant $r_{\rm diluted}$ contours roughly track the $1\sigma$ and $2\sigma$ upper boundaries of $r_{\rm PT}$, as expected from Eq.~(\ref{eq.rPT}).



Beyond the overall scaling between $r_{\rm PT}$ and $z_{\rm PT}$ and the similar bounds on $r_{\rm diluted}$, the detailed posterior shapes and the differences from the results without SN data (upper-left panel) depend on how each dataset probes the redshift-dependent expansion history. With Planck+DESI alone, neither transition parameter is well constrained, particularly in the low-redshift (small $z_{\rm PT}$) and small-conversion (low $r_{\rm PT}$) regions. This results in weak one-dimensional $95\%$ upper limits of $z_{\rm PT}<0.802$ and $r_{\rm PT}<0.794$ (Tab.~\ref{tab:zpt_rpt_constraints}). Pantheon+ also provides only ($1$D) upper limits, $z_{\rm PT}<0.839$ and $r_{\rm PT}<0.507$, without a preference for nonzero transition parameters. DES-Dovekie begins to localize the transition epoch, yielding
\begin{equation}
    z_{\rm PT}
    =
    0.150^{+0.560}_{-0.133}
    \qquad (95\%)\,,
\end{equation}
while the conversion fraction remains constrained only by an upper limit, $r_{\rm PT}<0.725$.

The strongest localization is obtained with Union3, for which both transition parameters have two-sided $95\%$ HPD credible intervals
\begin{equation}
    z_{\rm PT}
    =
    0.209^{+0.416}_{-0.169},
    \qquad
    r_{\rm PT}
    =
    0.285^{+0.404}_{-0.269}\,.
\end{equation}
Thus the progression from Pantheon+ through DES-Dovekie to Union3 is not simply a uniform tightening of the same posterior. Instead, these different SN data progressively shift the preferred region away from the $\Lambda$CDM-like low-$z_{\rm PT}$ and small-$r_{\rm PT}$ regimes, with Union3 showing the strongest preference for a nonzero $(z_{\rm PT}, r_{\rm PT})$ and a larger $r_{\rm diluted}$.

\begin{table}[t]
\centering
\caption{
Marginalized constraints on the phase-transition redshift
$z_{\rm PT}$ and conversion fraction $r_{\rm PT}$ for the different
data combinations. Central values denote posterior medians, and quoted uncertainties
correspond to the shortest (highest posterior density) 95\% credible
intervals. When the shortest 95\% interval extends to the physical
lower boundary at zero, we report a one-sided 95\% upper limit.
}
\label{tab:zpt_rpt_constraints}
\renewcommand{\arraystretch}{1.2}
\begin{tabular}{lcc}
\hline\hline
Dataset & $z_{\rm PT}$ & $r_{\rm PT}$ \\
\hline
No SNe
& $<0.802$
& $<0.794$ \\

Pantheon+
& $<0.839$
& $<0.507$ \\

DES-Dovekie
& $0.150^{+0.560}_{-0.133}$
& $<0.725$ \\

Union3
& $0.209^{+0.416}_{-0.169}$
& $0.285^{+0.404}_{-0.269}$ \\
\hline\hline
\end{tabular}
\end{table}


The fit including Union3 also favors a lower $H_0$ and a higher $\Omega_m$ compared to the other SN compilation.  As already seen in Fig.~\ref{fig:fopt_constraints}, these quantities and the $r_{\rm diluted}$ are strongly correlated: increasing $r_{\rm diluted}$ is associated with decreasing $H_0$ and therefore increasing $\Omega_m$. This correlation can be understood directly from the expansion history, as
we discuss below.

A larger $r_{\mathrm{diluted}}$ implies that the dark energy density in the past ($z > z_{\mathrm{PT}}$) was significantly higher than its present-day value, boosting the expansion rate $H(z)$ at intermediate and higher redshifts. Because the CMB tightly fixes the total line-of-sight comoving distance to last scattering, $D_M(z_*) = \int_0^{z_*} \frac{c\, dz}{H(z)}$, a larger expansion rate prior to the transition must be counterbalanced by a lower expansion rate at very late times, which directly pulls $H_0$ downward. Simultaneously, CMB acoustic peak geometries anchor the physical matter density $\omega_m \equiv \Omega_m h^2$ to high precision. Consequently, lowering $h \equiv H_0 / (100\text{ km s}^{-1}\text{ Mpc}^{-1})$ requires the fractional matter density $\Omega_m$ to increase, giving the positive correlation between $r_{\mathrm{diluted}}$ and $\Omega_m$.

The SN data sample the luminosity distance $D_{L}(z)$ densely at low redshift and are therefore
particularly sensitive to the shape of the expansion history. Each pair
$(z_{\rm PT}, r_{\rm PT})$ produces a distinct modification of $H(z)$,
and the SN likelihood favors those that best reproduce the observed
distance--redshift relation. The fact that the different SN compilations prefer different
values of PT parameters and $r_{\rm diluted}$ shows that, although all of them probe the
low-redshift expansion history, each weighing it somewhat differently.

Most importantly, the growing preference for a finite $z_{\rm PT}$,
from Pantheon+ through DES-Dovekie to Union3, suggests that at least
some compilations are sensitive not only to the total amount of
late-time dark-sector evolution but also to when that evolution occurs.

\subsection{Comparison of dark-energy models}
\label{sec:DE_model_comparison}

We now compare the matter-transition model (mPT) with three benchmark dark-energy scenarios: $\Lambda$CDM,  $w_0w_a$CDM, and
its non-phantom restricted counterpart, NPDDE. The latter two provide
useful phenomenological comparisons because they allow the dark-energy
density to evolve smoothly, whereas mPT realizes the evolution through
a localized PT.

\begin{figure}
    \centering
    \includegraphics[width=1.0\linewidth]{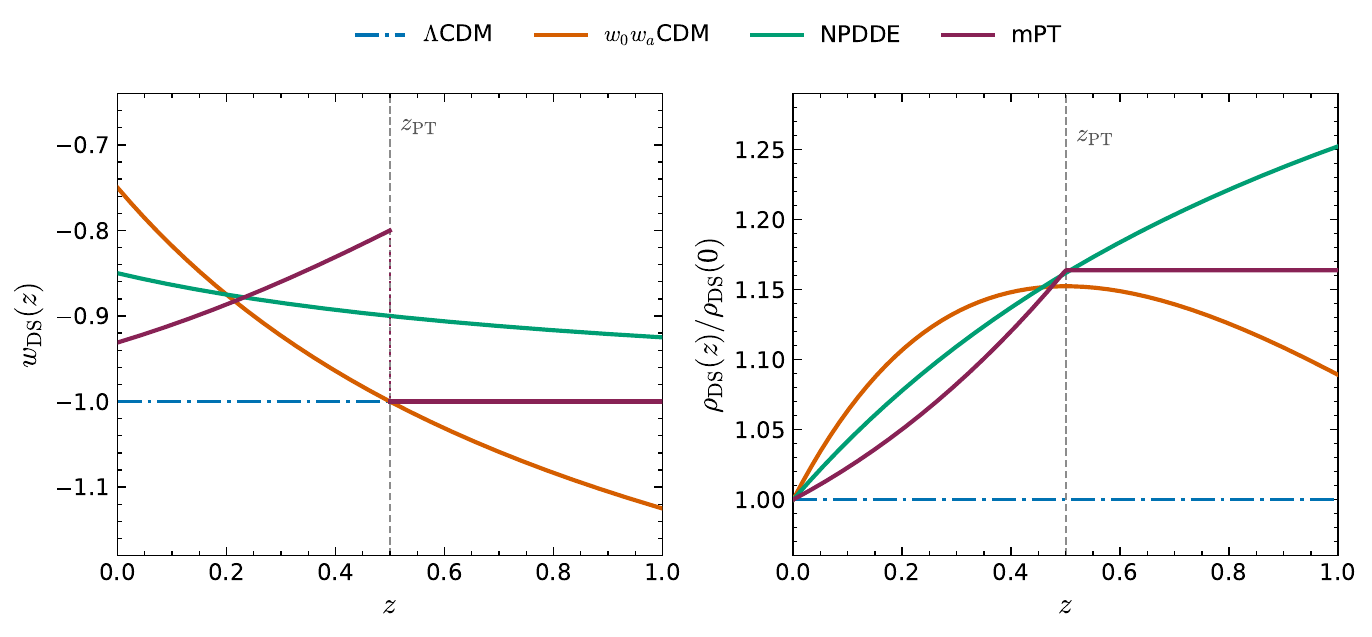}
    \caption{
    Illustrative evolution of the dark-sector equation of state
    $w_{\rm DS}(z)$ and normalized energy density
    $\rho_{\rm DS}(z)/\rho_{\rm DS}(0)$ for $\Lambda$CDM,
     $w_0w_a$CDM, NPDDE, and the matter-transition model
    mPT. $\Lambda$CDM remains fixed at $w=-1$. 
    $w_0w_a$CDM permits smooth evolution through the phantom divide,
    while NPDDE restricts the CPL trajectory to $w(z)\geq-1$. In mPT,
    the dark sector is vacuum-like before the transition, undergoes a
    finite excursion to $w_{\rm DS}>-1$, and subsequently evolves back
    toward $-1$ as the matter-like daughter component dilutes. The
    parameter choices are illustrative and are intended to highlight
    the qualitatively different dark-sector histories.
    }
    \label{fig:wz_DSmodels}
\end{figure}

Fig.~\ref{fig:wz_DSmodels} emphasizes that these models can generate late-time evolution through qualitatively different mechanisms.
 $w_0w_a$CDM allows a smooth phantom-crossing trajectory, NPDDE allows only smooth non-phantom evolution, while mPT produces a
localized non-phantom departure from vacuum domination. Their dark-sector equations of state, $w_{\rm DS}(z)$, therefore evolve quite differently. Unlike the smoothly evolving models, mPT has a positive slope in $w_{\rm DS}$ as a function of redshift after the transition ($w$ decreases with $z$). Thus, although the effective $w_{\rm DS}$  may look similar over the intermediate late-time range $0\lesssim z\lesssim0.5$, the redshift evolution of $w_{\rm DS}(z)$ differs significantly among these models.
A comparison
directly in terms of $w_0$, $w_a$, or $(z_{\rm PT},r_{\rm PT})$ is
therefore not particularly informative, since these parameters do not
have a common physical interpretation across models.

We note that the DESI collaboration tested \(w(z)\) using independent amplitudes in redshift bins~\cite{DESI:2025fii}. The lowest-redshift bin favors \(w>-1\), while the median amplitudes of $w(z)$ in the higher-redshift bins lie below \(-1\). Those amplitudes, however, are at most \(2\sigma\) from \(w=-1\). Their binned results support a low-redshift departure from \(\Lambda\)CDM without imposing the CPL  form, and are consistent with a crossing-like trend. But because the inferred crossing depends on the binning, they do not robustly establish whether or where \(w(z)\) crosses \(-1\). Our mPT comparison asks a related question: whether a rapid, non-phantom transition can produce a similar integrated change in the expansion history.

To place the models on a common footing, we characterize the accumulated late-time change in the dark-sector energy density. For each model and parameter point, we define the matter--dark-sector equality redshift
$z_{\rm eq}$ by
\begin{equation}
    \rho_{\rm DS}(z_{\rm eq})
    =
    \rho_{m}(z_{\rm eq})\,,
\label{eq:zDSeq}
\end{equation}
where $\rho_{m}$ counts only baryons and pre-transition dark matter. Similar to $r_{\rm diluted}$ in the previous section, we introduce the fractional reduction in the dark-sector density between this epoch and today,
\begin{equation}
    f_{\rm DS}^{\rm eq}
    \equiv
    \frac{\rho_{\rm DS}(z_{\rm eq})-\rho_{\rm DS}(0)}
         {\rho_{\rm DS}(z_{\rm eq})}\,.
\label{eq:fDSeq}
\end{equation}
Notice that $f_{\rm DS}^{\rm eq}$ vanishes identically in $\Lambda$CDM. 

The definition of $f_{\rm DS}^{\rm eq}$ is similar to $r_{\rm diluted}$ in Eq.~(\ref{eq:rdil_results}), which quantifies the fractional change in dark-sector energy, but uses $z_{\rm eq}$ instead of $z_{\rm PT}$ as the reference transition redshift to accommodate different dark energy models. 
For a continuously evolving and separately conserved dark-energy
component, 
\begin{equation}
    \frac{\rho_{\rm DS}(z)}
         {\rho_{\rm DS}(0)}
    =
    \exp\left[
        3\int_0^{z}
        \frac{1+w(z)}{1+z}\,dz
    \right].
\label{eq:rhoeq_integrated_w}
\end{equation}
The definitions in Eqs.~(\ref{eq:zDSeq}) and (\ref{eq:fDSeq}) then allow us to infer that
\begin{equation}
    \left\langle1+w\right\rangle_{\rm eq}
    =
    -\frac{\ln\!\left(1-f_{\rm DS}^{\rm eq}\right)}
           {3\ln(1+z_{\rm eq})}\,,
\label{eq:fDSeq_wavg}
\end{equation}
where \begin{equation}
    \left\langle1+w\right\rangle_{\rm eq}
    \equiv
    \frac{1}{\ln(1+z_{\rm eq})}
    \int_0^{z_{\rm eq}}
    \frac{1+w(z)}{1+z}\,dz \,.
\label{eq:wavg_eq}
\end{equation}
Hence, $f_{\rm DS}^{\rm eq}$ measures an integrated late-time mode of the
dark-energy evolution. In particular, $0<f_{\rm DS}^{\rm eq}<1$ implies
$\langle1+w\rangle_{\rm eq}>0$, thus indicating a preference for a positive departure from cosmological constant dark-energy behavior. 

\begin{figure}[t]
    \centering
    \includegraphics[width=0.48\linewidth]{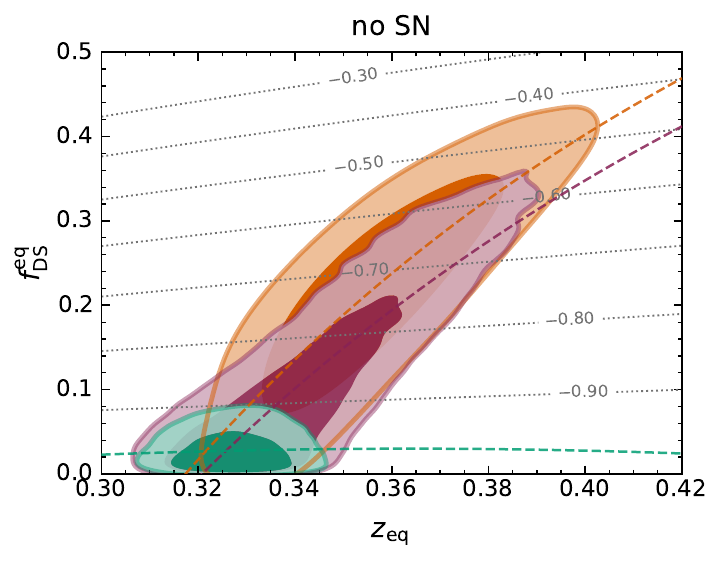}
    \includegraphics[width=0.48\linewidth]{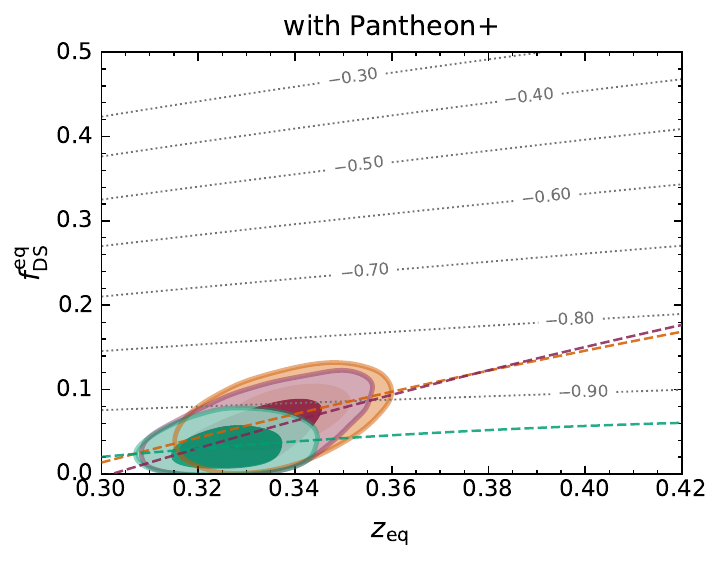}\hfill
    \includegraphics[width=0.48\linewidth]{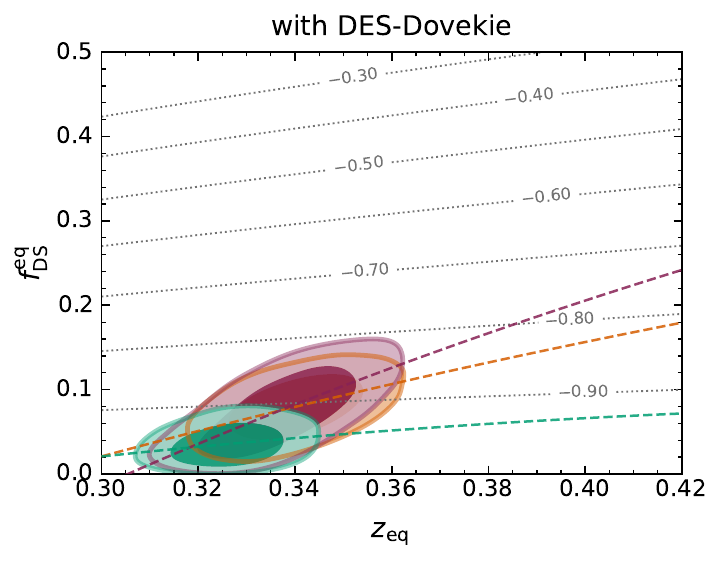}
    \includegraphics[width=0.48\linewidth]{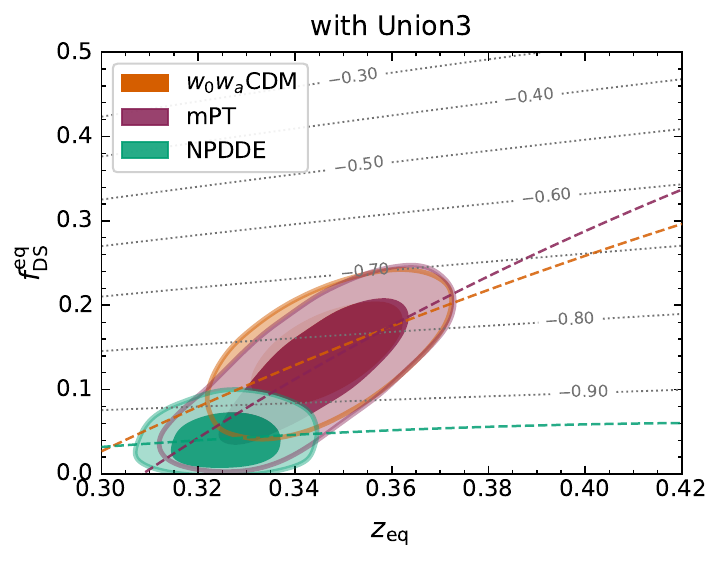}\hfill
    \caption{
    Marginalized constraints in the
    $(z_{\rm eq},f_{\rm DS}^{\rm eq})$ plane for 
    $w_0w_a$CDM, NPDDE, and mPT. The four panels show CMB+BAO
    alone and after adding Pantheon+, DES-Dovekie, and Union3 SNe samples.
    The addition of SNe substantially restricts the allowed
    late-time dark-sector evolution. In particular, 
    $w_0w_a$CDM and mPT are driven toward similar regions of the
    $(z_{\rm eq},f_{\rm DS}^{\rm eq})$ plane despite their
    qualitatively different dynamics, while NPDDE generally favors
    a smaller net reduction in the dark-sector density. The dotted curves show the contours of constant $\left<w\right>_{\rm{eq}}$ as inferred from Eq.~\eqref{eq:fDSeq_wavg}. The dashed curves show the matter--dark-sector equality relation in Eq.~\eqref{eq:fDSeq_Omegam} evaluated using Eq.~\ref{eq:f_ridge_fit}.}
    \label{fig:fds_zeq_grid}
\end{figure}

In Fig.~\ref{fig:fds_zeq_grid} we plot  marginalized 2D posterior in ($z_{\rm eq},~f_{\rm DS}^{\rm eq}$) parameter space for  $w_0w_a$CDM, NPDDE, and mPT dark-sector models. The four panels in the figure show CMB+BAO alone and after including each of the three SNe samples. When SNe sample is included, 
$w_0w_a$CDM and mPT models occupy similar regions in the $(z_{\rm eq},f_{\rm DS}^{\rm eq})$ plane, while the restricted NPDDE shows marginal deviations from a cosmological constant, and hence generally favors a smaller net reduction in the dark-sector density. In Tab.~\ref{tab:zeq_R_w} we quote marginalized constraints on 
$z_{\rm eq}$, $f_{\rm DS}^{\rm eq}$, and the logarithmically weighted mean
$\langle1+w\rangle_{\rm eq}$.

Fig.~\ref{fig:fds_zeq_grid} and
Tab.~\ref{tab:zeq_R_w}  highlight two key features. First, with CMB+BAO alone, both $z_{\rm eq}$ and $f_{\rm DS}^{\rm eq}$ remain weakly constrained across the different transition models, particularly in $w_0w_a$CDM and mPT. Including SN data substantially reduces this freedom. Second, with SN data included, the $w_0w_a$CDM and mPT scenarios favor similar values of $z_{\rm eq}$ and $f_{\rm DS}^{\rm eq}$, despite exhibiting very different dark-sector energy evolutions. For example, the 1D posterior of  $w_0w_a$CDM with Union3 is ($95\%$ intervals)
\begin{equation}
    f_{\rm DS}^{\rm eq}
    =
    0.144^{+0.079}_{-0.082}\,,
\end{equation}
and the mPT model takes a similar value
\begin{equation}
    f_{\rm DS}^{\rm eq}
    =
    0.126^{+0.091}_{-0.111}
\end{equation}
with corresponding equality redshifts
$z_{\rm eq}=0.346^{+0.020}_{-0.020}$ and
$0.345^{+0.023}_{-0.025}$. Thus the two models  favor nearly the same accumulated reduction in the dark-sector density, even though, as shown in Fig.~\ref{fig:wz_DSmodels}, $w_0w_a$CDM realizes it through smooth phantom-crossing evolution with $dw/dz<0$, whereas mPT produces a localized non-phantom transition with $dw/dz>0$ after the transition.

Fig.~\ref{fig:fds_zeq_grid} also shows that the posterior of $f_{\rm DS}^{\rm eq}$ depends strongly on the SN sample used for the analysis. As given in Tab.~\ref{tab:zeq_R_w}, the energy ratio with Pantheon+ favors only a modest departure from $f_{\rm DS}^{\rm eq}=0$, DES-Dovekie prefers a larger reduction, and Union3 produces the strongest shift. Interpreting these shifts as evidence for a decreasing dark-sector density requires some care, however. Because mPT and NPDDE impose $f_{\rm DS}^{\rm eq}\geq0$ by construction, their posteriors alone cannot establish such a preference. In contrast, $w_0w_a$CDM can explore either sign, so its shift toward $f_{\rm DS}^{\rm eq}>0$, most notably for DES-Dovekie and Union3, provides the more direct indication that the dark-sector density near matter--dark-sector equality was larger than it is today.

NPDDE provides an important contrast with mPT and $w_0w_a$CDM~\cite{Vagnozzi:2018jhn,PhysRevD.111.083507}. Because $w(z)\geq-1$ at all redshifts, its dark-sector density can only increase toward the past. In mPT, by contrast, the density is constant above $z_{\rm PT}$, while in $w_0w_a$CDM the phantom regime at higher redshift allows it to turn over and decrease again. Without such a turnover, a large late-time reduction in NPDDE would leave excess dark-sector density at the redshifts probed by the distance data. Its non-phantom evolution must therefore remain closer to a cosmological constant, yielding a smaller $f_{\rm DS}^{\rm eq}$. With Union3, the 95\% upper limit is \(f_{\rm DS}^{\rm eq}<0.09\) for NPDDE, which is much lower compared with \(<0.217\) for mPT and \(<0.223\) for \(w_0w_a\)CDM.


Fig.~\ref{fig:fds_zeq_grid} also shows that the two-dimensional
posteriors align along a degeneracy direction in the
$(z_{\rm eq},f_{\rm DS}^{\rm eq})$ plane. To understand its orientation,
we use the matter--dark-sector equality condition,
$\rho_{\rm m}(z_{\rm eq})=\rho_{\rm DS}(z_{\rm eq})$, from
Eq.~(\ref{eq:zDSeq}). In a flat universe, this gives
\begin{equation}
    1-f_{\rm DS}^{\rm eq}
    =
    \frac{1-\Omega_m}{\Omega_m}
    (1+z_{\rm eq})^{-3}.
\label{eq:fDSeq_Omegam}
\end{equation}
For example, with $\Omega_m\simeq0.3$, varying $z_{\rm eq}$ from $0.32$ to $0.36$ changes $f_{\rm DS}^{\rm eq}$ from $\simeq0$ to $\simeq0.1$, which roughly reproduces the tilt of the posteriors in Fig.~\ref{fig:fds_zeq_grid}.
More generally, differentiating Eq.~(\ref{eq:fDSeq_Omegam}) gives
\begin{equation}
    \frac{df_{\rm DS}^{\rm eq}}{dz_{\rm eq}}
    =
    \underbrace{
    \frac{3(1-f_{\rm DS}^{\rm eq})}{1+z_{\rm eq}}
    }_{\text{fixed }\Omega_m}
    +
    \underbrace{
    \frac{1-f_{\rm DS}^{\rm eq}}
         {\Omega_m(1-\Omega_m)}
    \frac{d\Omega_m}{dz_{\rm eq}}
    }_{\text{variation of }\Omega_m}.
\label{eq:fDSeq_slope}
\end{equation}
Near the posterior center, the first term is approximately $2$. The second term accounts for the variation of $\Omega_m$ along the
posterior ridge. The CMB constrains the physical matter density $\omega_m=\Omega_m h^2$ tightly, while the distance measurements
constrain combinations of $h$ and $\Omega_m$. Consequently, $\Omega_m$ can vary systematically with $z_{\rm eq}$.

The sign of the second term is determined by 
$d\Omega_m/dz_{\rm eq}$. In models such as NPDDE, whose posterior remains close to the $\Lambda$CDM boundary ($f_{\rm DS}^{\rm eq}\simeq0$), the equality relation gives the usual anti-correlation: increasing $\Omega_m$ tends to lower
$z_{\rm eq}$. This makes the second term negative and reduces the positive fixed-$\Omega_m$ contribution to the total slope. Models
that allow a larger late-time change in the dark-sector density can instead have $\Omega_m$ increase with $z_{\rm eq}$ along the ridge.
The resulting positive second term then adds to the fixed-$\Omega_m$ contribution, thereby producing a steep degeneracy direction. We find that the correlation of $\Omega_m$ with $z_{\rm eq}$ steepens the mPT and $w_0w_a$CDM slopes with Union3 and flattens them with Pantheon+, affecting the posteriors as shown in
Fig.~\ref{fig:fds_zeq_grid}. The dashed curves in Fig.~\ref{fig:fds_zeq_grid} show this relation, constructed from the posterior correlation between
$\Omega_m$ and $z_{\rm eq}$  as described in detail in App.~\ref{app:fds_zeq_ridge}.

\begin{table*}[t]
\centering
\caption{
Marginalized constraints on the matter--dark-sector equality redshift
$z_{\rm eq}$, the fractional dark-sector energy reduction
$f_{\rm DS}^{\rm eq}$, and the logarithmically weighted mean
$\langle1+w\rangle_{\rm eq}$. Quoted uncertainties correspond to the
$95\%$ credible intervals.
}
\label{tab:zeq_R_w}
\renewcommand{\arraystretch}{1.25}
\begin{tabular}{llccc}
\hline\hline
Dataset & Model
& $z_{\rm eq}$
& $f_{\rm DS}^{\rm eq}$
& $\langle 1+w\rangle_{\rm eq}$ \\
\hline

No SNe
& $w_0w_a$CDM
& $0.356^{+0.033}_{-0.030}$
& $0.217^{+0.185}_{-0.187}$
& $0.269^{+0.252}_{-0.234}$ \\
& NPDDE
& $0.327^{+0.015}_{-0.015}$
& $0.023^{+0.041}_{-0.022}$
& $<0.078$ \\
& mPT
& $0.338^{+0.040}_{-0.025}$
& $<0.285$
& $<0.354$ \\
& $\Lambda$CDM
& $0.328^{+0.014}_{-0.015}$
& $0$
& $0$ \\
\hline

Pantheon+
& $w_0w_a$CDM
& $0.337^{+0.018}_{-0.018}$
& $0.067^{+0.051}_{-0.054}$
& $0.080^{+0.062}_{-0.064}$ \\
& NPDDE
& $0.326^{+0.015}_{-0.016}$
& $0.031^{+0.035}_{-0.027}$
& $0.037^{+0.042}_{-0.034}$ \\
& mPT
& $0.331^{+0.020}_{-0.019}$
& $0.046^{+0.054}_{-0.044}$
& $0.055^{+0.063}_{-0.053}$ \\
& $\Lambda$CDM
& $0.325^{+0.014}_{-0.015}$
& $0$
& $0$ \\
\hline

DES-Dovekie
& $w_0w_a$CDM
& $0.340^{+0.018}_{-0.018}$
& $0.080^{+0.050}_{-0.051}$
& $0.094^{+0.061}_{-0.059}$ \\
& NPDDE
& $0.327^{+0.015}_{-0.016}$
& $0.034^{+0.033}_{-0.031}$
& $0.041^{+0.042}_{-0.036}$ \\
& mPT
& $0.337^{+0.020}_{-0.022}$
& $0.075^{+0.062}_{-0.068}$
& $0.089^{+0.075}_{-0.081}$ \\
& $\Lambda$CDM
& $0.324^{+0.015}_{-0.014}$
& $0$
& $0$ \\
\hline

Union3
& $w_0w_a$CDM
& $0.346^{+0.020}_{-0.020}$
& $0.144^{+0.079}_{-0.082}$
& $0.174^{+0.099}_{-0.102}$ \\
& NPDDE
& $0.326^{+0.016}_{-0.015}$
& $0.040^{+0.043}_{-0.037}$
& $0.048^{+0.053}_{-0.045}$ \\
& mPT
& $0.345^{+0.023}_{-0.025}$
& $0.126^{+0.091}_{-0.111}$
& $0.152^{+0.114}_{-0.134}$ \\
& $\Lambda$CDM
& $0.326^{+0.015}_{-0.014}$
& $0$
& $0$ \\
\hline\hline
\end{tabular}
\end{table*}

\begin{figure}[t]
    \centering
    \includegraphics[width=0.33\linewidth]{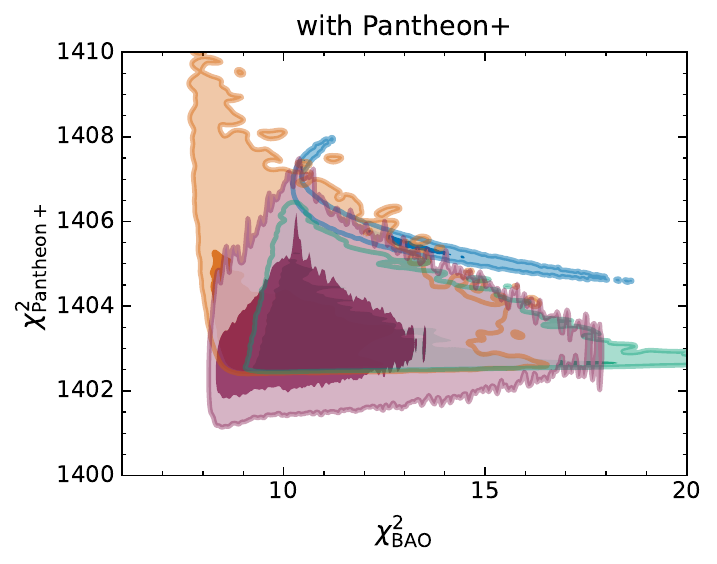}~
    \includegraphics[width=0.33\linewidth]{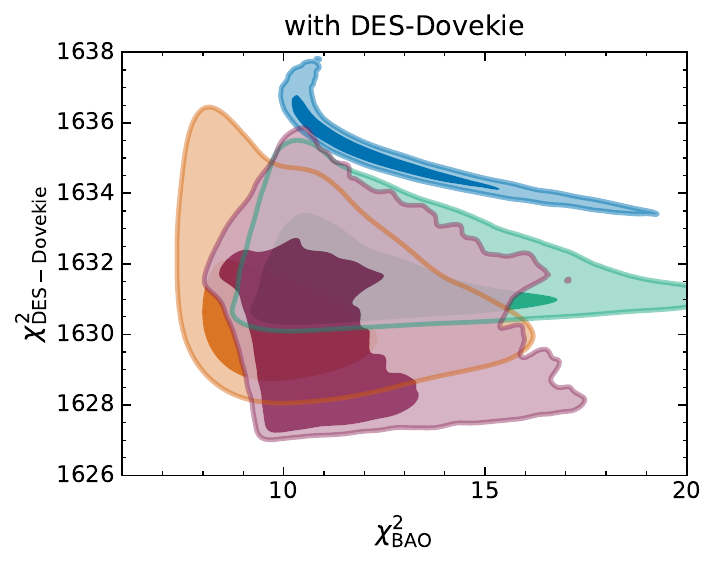}~
    \includegraphics[width=0.33\linewidth]{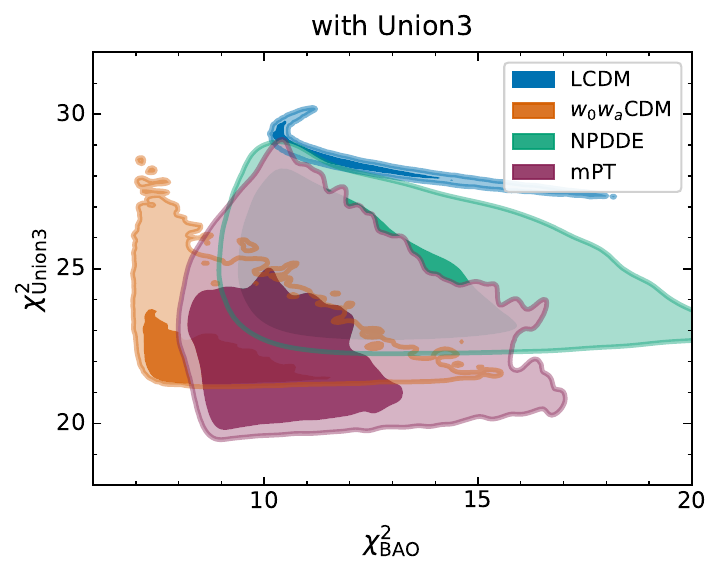}
    \caption{
    Marginalized 2D posteriors in the
    $\chi^2_{\rm BAO}$--$\chi^2_{\rm SN}$ plane for $\Lambda$CDM,
     $w_0w_a$CDM, NPDDE, and mPT. The panels correspond
    to Pantheon+, DES-Dovekie, and Union3. The mPT model generally
    occupies regions with lower $\chi^2_{\rm SN}$ than 
    $w_0w_a$CDM, while $w_0w_a$CDM reaches lower
    $\chi^2_{\rm BAO}$. The two models therefore improve the joint
    late-time fit through different combinations of BAO and SN
    likelihood contributions.
    }
    \label{fig:supernovae_grid}
\end{figure}

We emphasize that \(z_{\rm eq}\) and \(f_{\rm DS}^{\rm eq}\) are derived quantities, not directly measured observables. They provide a common physical description of the late-time evolution preferred by the distance data. Similar preferred values of \(f_{\rm DS}^{\rm eq}\) also do not mean that the models fit each dataset equally well. Fig.~\ref{fig:supernovae_grid} separates the BAO and SN contributions and reveals a trade-off: mPT generally fits the supernova data better, while  \(w_0w_a\)CDM fits DESI BAO better. The data therefore retains mild sensitivity to the redshift profile of the dark-sector evolution, even when its total accumulated change is similar.

\begin{figure}[h]
    \centering
    \includegraphics[width=0.4\linewidth]{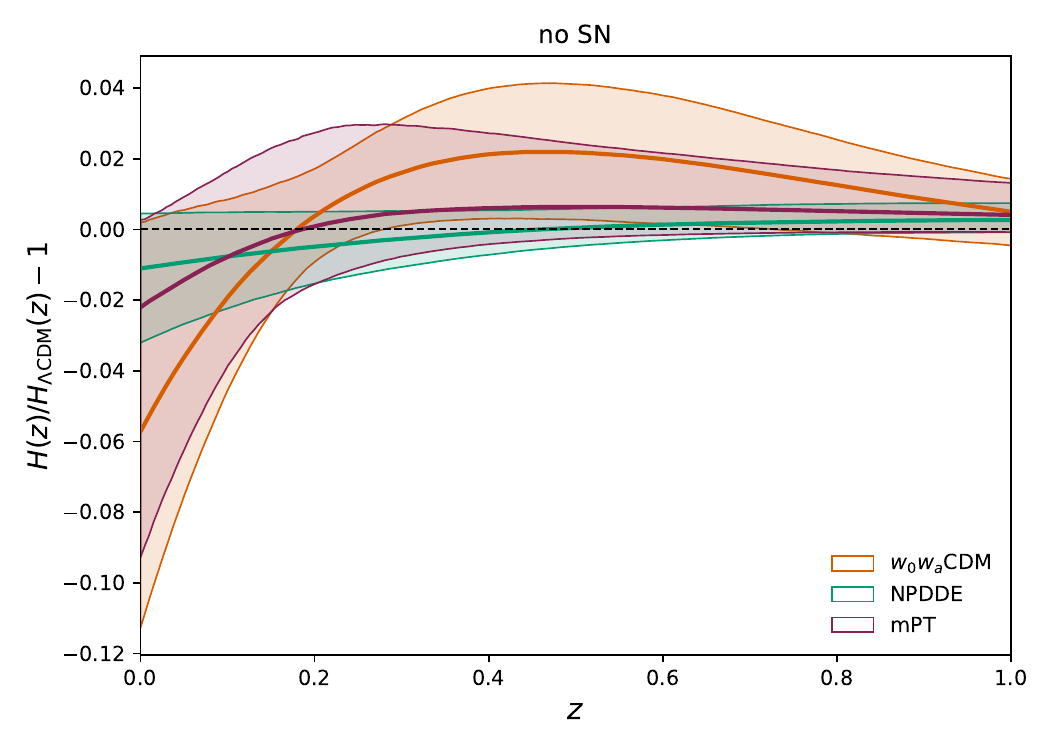}
    \includegraphics[width=0.4\linewidth]{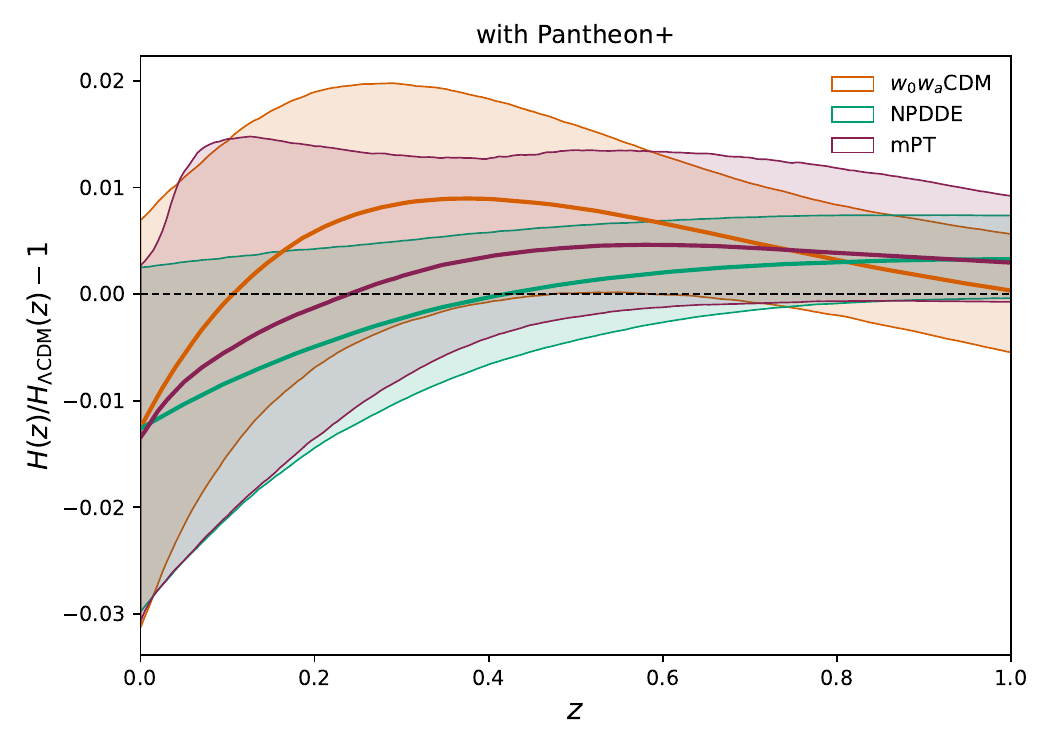}\\
    \includegraphics[width=0.4\linewidth]{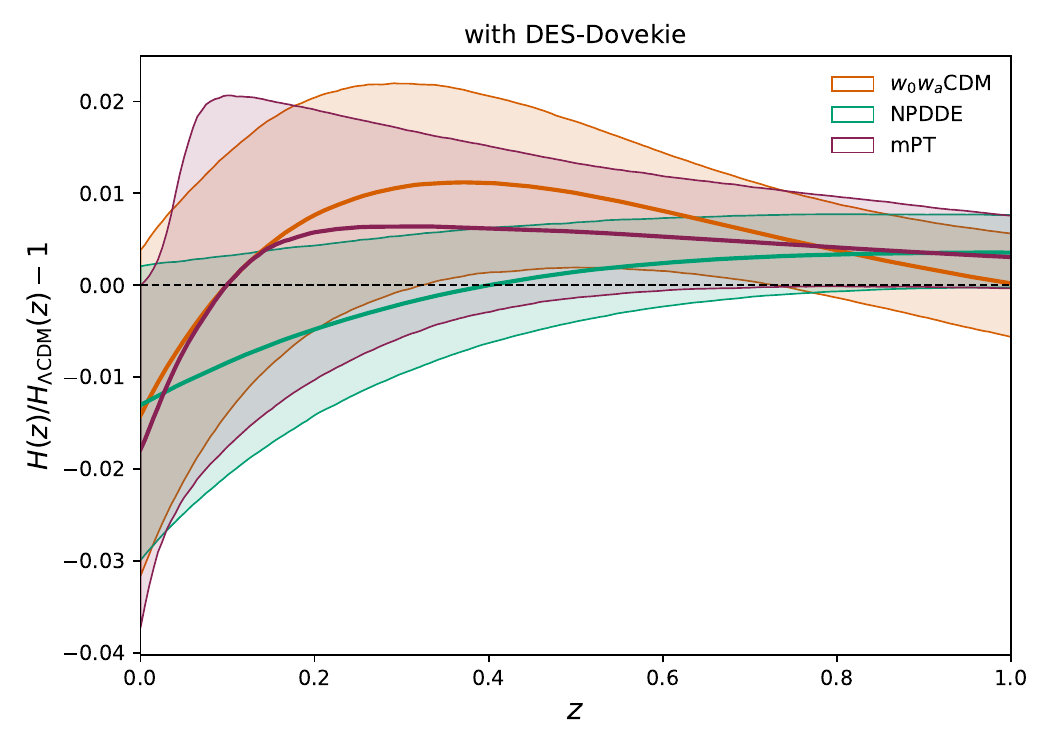}
    \includegraphics[width=0.4\linewidth]{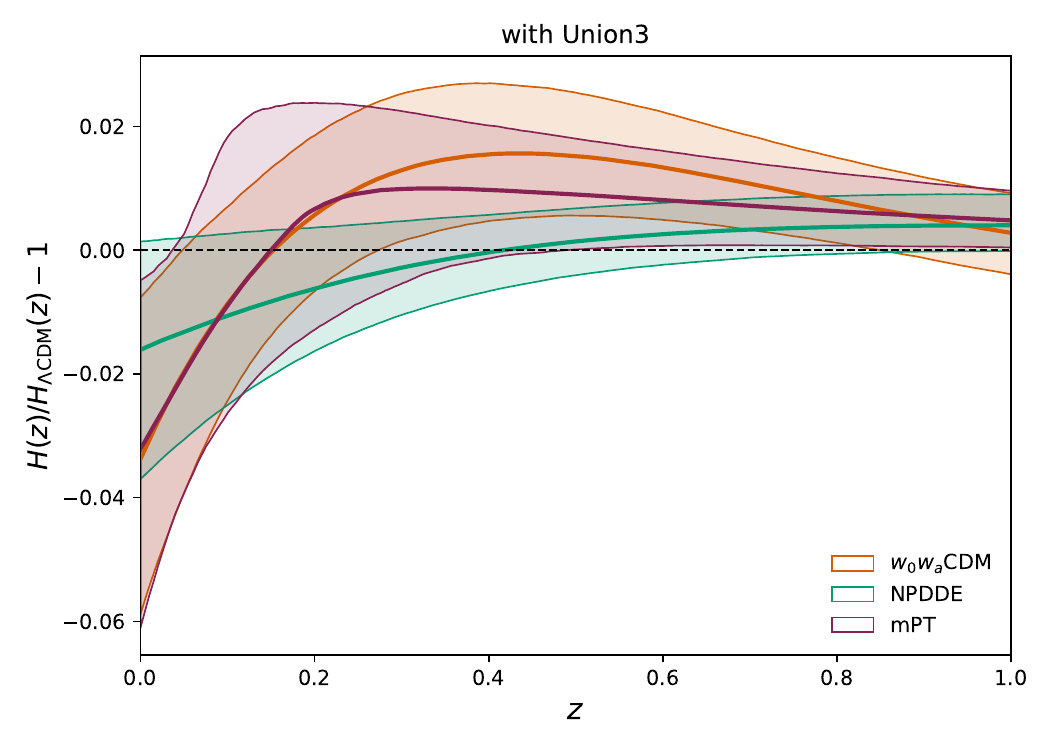}
    \caption{
    Fractional deviation of the expansion rate from the $\Lambda$CDM
    prediction, $H(z)/H_{\Lambda{\rm CDM}}(z)-1$, for
    $w_0w_a$CDM, NPDDE, and mPT. The shaded regions denote the
    pointwise 95\% credible intervals obtained from independent
    posterior draws of each dark-energy model and $\Lambda$CDM, with
    the solid curves showing the median. Each model retains its own
    posterior distributions of $H_0$, $\Omega_m$, and dark-energy
    parameters. The horizontal dashed line denotes the $\Lambda$CDM
    prediction.
    }
    \label{fig:Hz}
\end{figure}

The origin of the BAO--SN trade-off becomes clearer when the corresponding expansion histories are examined in Fig.~\ref{fig:Hz}. Despite the very different dark-sector energy evolutions,
 $w_0w_a$CDM and mPT generate a broadly similar evolution of $H(z)$: relative to $\Lambda$CDM, the expansion rate is suppressed at very low redshift, crosses the $\Lambda$CDM prediction around
$z\sim0.1$--$0.2$, and is modestly enhanced at intermediate redshift before approaching the $\Lambda$CDM behavior again toward $z\sim1$.


This difference in redshift localization directly explains the BAO--SN
trade-off in Fig.~\ref{fig:supernovae_grid}. Supernovae densely probe
$z\lesssim 0.4$ and are primarily sensitive to the low-redshift shape of
$D_L(z)$, which favors a rapid change in $H(z)$ around $z_{\rm PT}\sim 0.2$
that mPT can supply without altering $z>z_{\rm PT}$. By contrast, for
$z>z_{\rm PT}$ the dark-sector density in mPT remains constant, leaving
no extra freedom across the $z\sim 0.5$--$1.5$ DESI BAO bins. 
$w_0w_a$CDM, whose density turnover at $z_{\rm turn}\sim 0.4$ is set by the
balance between low-$z$ SN/BAO constraints ($w>-1$ at $z<z_{\rm turn}$) and
higher-$z$ BAO plus CMB $\theta_*$ constraints ($w<-1$ at $z>z_{\rm turn}$),
distributes its evolution smoothly over $z\sim 0.3$--$1.5$ and thus fits
the multi-bin BAO measurements better.

\begin{figure}[t]
    \centering
    \includegraphics[width=0.24\linewidth]{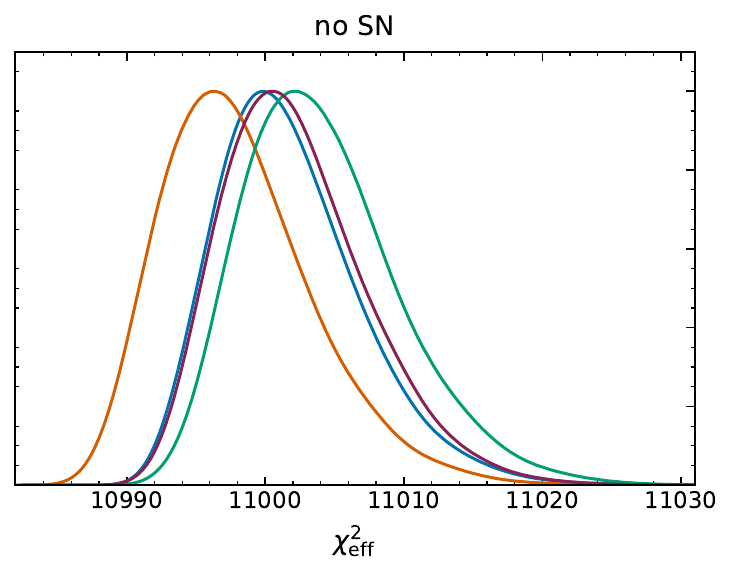}
    \includegraphics[width=0.24\linewidth]{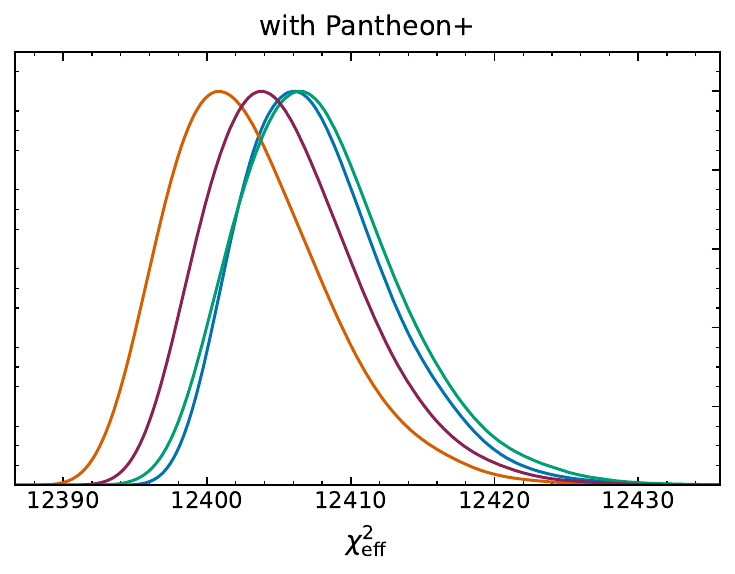}
    \includegraphics[width=0.24\linewidth]{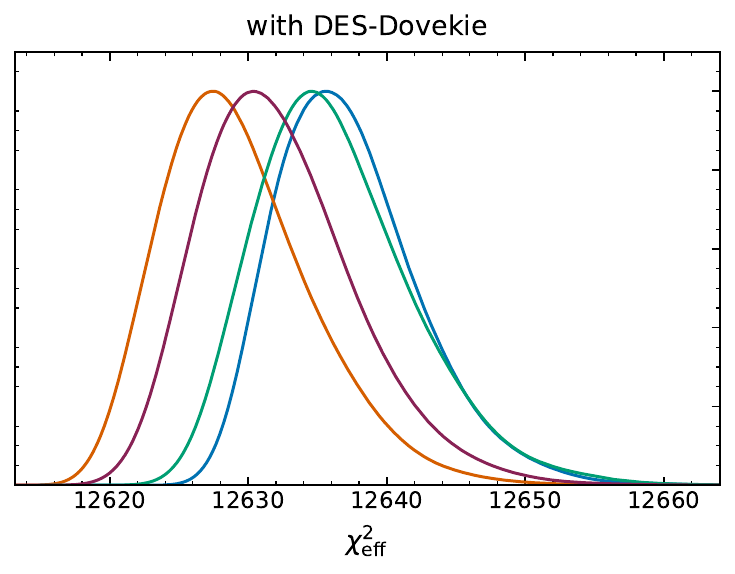}
    \includegraphics[width=0.24\linewidth]{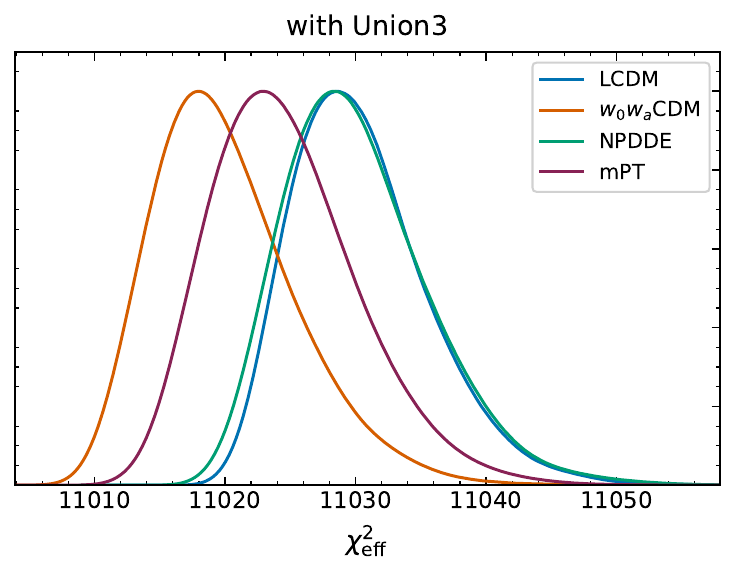}
    \caption{
    Posterior distributions of the total $\chi^2$ for $\Lambda$CDM,
     $w_0w_a$CDM, NPDDE, and mPT. The four panels
    correspond to Planck+DESI alone and to the addition of Pantheon+,
    DES-Dovekie, and Union3 SNe. These distributions characterize the
    fit quality across posterior-supported parameter volume rather than
    only at the best-fit point.  $w_0w_a$CDM is shifted
    toward lower total $\chi^2$ for all data combinations. The mPT
    distribution moves progressively toward lower $\chi^2$ once SNe
    are included, while NPDDE remains comparatively close to
    $\Lambda$CDM.
    }
    \label{fig:chi2full}
\end{figure}

The total posterior $\chi^2$ distributions in Fig.~\ref{fig:chi2full} complete this comparison. With CMB+BAO alone,  $w_0w_a$CDM is clearly shifted toward lower $\chi^2$, whereas mPT overlaps substantially with $\Lambda$CDM.
Adding SNe improves the relative performance of mPT, most visibly for
DES-Dovekie and Union3, but  $w_0w_a$CDM remains the best fitted model with a lower total $\chi^2$. This advantage reflects the CMB+BAO combination, where the CMB constraints are compatible with the parameter region that gives \(w_0w_a\)CDM its best BAO fit. NPDDE, despite allowing nonzero late-time evolution, remains much closer to $\Lambda$CDM. 

Taken together, these comparisons suggest that the distance data respond primarily to the accumulated late-time change in the dark-sector density and modestly to its redshift profile. With supernova data included, mPT and \(w_0w_a\)CDM favor similar accumulated changes despite their different dynamics, but their redshift profiles are not interchangeable. \(w_0w_a\)CDM fits DESI BAO better, while mPT generally fits the supernova distances better. Overall, \(w_0w_a\)CDM provides the better fit, but it does so by crossing the phantom divide.
A rapid, non-phantom transition can reproduce much of the same integrated change in the expansion history, with a modest loss in overall fit quality. Thus, the mPT provides a viable alternative to the smooth \(w_0w_a\) description.

\section{Discussion and conclusions}
\label{sec:discussion}
The DESI BAO and Type~Ia supernova measurements have renewed interest in late-time departures from a cosmological constant. While $w_0w_a$CDM describes these data through phantom crossing, we investigate whether a physically conventional mechanism can explain the same preference: a rapid, low-redshift PT that converts part of the dark-sector vacuum energy into a daughter fluid with a different equation of state. Such transitions arise naturally in theories with a landscape of vacua, respect the null energy condition, and occur on timescales far shorter than the Hubble time.

Our Bayesian analysis when including SN data shows that the data primarily constrain the net dilution of dark-sector energy rather than the redshift evolution of the daughter fluid. The posteriors for $r_{\rm diluted}$, $\Omega_m$, and $H_0$ are nearly identical for all three choices of the daughter-fluid equation of state $w$, even though the corresponding contours in the native transition parameters $(z_{\rm PT}, r_{\rm PT})$ differ visibly (Fig.~\ref{fig:fopt_constraints}). This insensitivity follows from the structure of the expansion history. At redshifts above the transition, $z > z_{\rm PT}$, the dark-sector density depends only on $r_{\rm diluted}$. Below the transition, the leading-order correction to the comoving distance is again independent of $w$, and the daughter equation of state enters only at higher order in $z_{\rm PT}$ (Eq.~(\ref{eq:dm_small_f_low_z})). Late-time expansion data alone are therefore unlikely to reveal the nature of the daughter component.

Besides $r_{\rm diluted}$, the preferred PT redshift also depends on the SN sample. With Planck+DESI alone or with Pantheon+, the PT parameters are constrained only from above, with the posteriors extending to the $\Lambda$CDM limit. DES-Dovekie begins to localize the transition, while Union3 yields two-sided $95\%$ credible intervals for both $z_{\rm PT} = 0.209^{+0.416}_{-0.169}$ and $r_{\rm PT} = 0.285^{+0.404}_{-0.269}$, indicating that the Union3’s marginalized posteriors disfavor the zero-transition limits (or $\Lambda$CDM) at the quoted 95\% level. Thus, the SN compilations differ not only in the amount of late-time evolution they favor but also in the preferred transition redshift. Whether the data favor a finite-redshift PT therefore remains sensitive to the choice of SN sample.

To compare the PT model with other evolving dark energy models, we introduce $f_{\rm DS}^{\rm eq}$, which quantifies the fractional reduction in dark-sector density from matter--dark-sector equality ($z_{\rm eq}$) to today. When SN data are included, the matter-transition model and $w_0w_a$CDM have overlapping constraints and similar posterior medians in $(z_{\rm eq}, f^{\rm eq}_{\rm DS})$. For Union3, for example, both favor $f^{\rm eq}_{\rm DS}\simeq 0.13$--$0.14$, despite their distinct physical mechanisms. The $w_0w_a$CDM model achieves this through a smooth evolution that is phantom in the past and crosses $w=-1$ at late times, 
whereas in mPT the dark sector behaves as a cosmological constant until the transition, jumps abruptly to $w_{\rm DS} > -1$, and then relaxes back toward $w_{\rm DS} = -1$ as the daughter component dilutes, without ever becoming phantom. In contrast, the NPDDE model we consider, in which the dark-sector energy density continues to increase toward higher redshifts, allows a much smaller reduction, with $f^{\rm eq}_{\rm DS}\lesssim 0.09$ for Union3. 

Similar accumulated dilution $f^{\rm eq}_{\rm DS}$  does not imply similar fits. The mPT model consistently achieves lower $\chi^2_{\rm SN}$, while $w_0w_a$CDM yields lower $\chi^2_{\rm BAO}$ (Fig.~\ref{fig:supernovae_grid}). This trade-off reflects their different expansion histories (Fig.~\ref{fig:Hz}). Both models suppress $H(z)$ at very low redshift and enhance it at intermediate redshift, but mPT concentrates its evolution below $z_{\rm PT}\sim 0.2$, better fitting the densely sampled SN data while leaving the dark-sector density nearly constant across the DESI bins at $z\sim 0.5$--$1.5$. In contrast, $w_0w_a$CDM evolves smoothly across this range and better fits the BAO data. Consequently, $w_0w_a$CDM retains a modest advantage in the overall fit, driven by CMB+BAO, while mPT substantially improves over $\Lambda$CDM when SN data are included. NPDDE remains close to $\Lambda$CDM.

To summarize, our results show that the distance data favor late-time evolution but do not uniquely determine its physical realization. With supernova data included, mPT and \(w_0w_a\)CDM favor similar accumulated changes in the dark-sector density, despite their different redshift histories. The \(w_0w_a\)CDM fit favors a phantom crossing. DESI’s binned reconstruction finds a qualitatively similar trend, although their higher-redshift bins remain individually consistent with \(w=-1\) within \(2\sigma\) and the inferred crossing depends on the binning. Thus, current results support late-time evolution and a crossing-like trend, but do not robustly establish the existence or redshift of a phantom crossing. Our analysis shows that a rapid, non-phantom PT can reproduce much of the same accumulated density change and fit the combined data at a modest cost in overall marginalized \(\chi^2\). The BAO–supernova trade-off also shows that the redshift profile remains relevant: \(w_0w_a\)CDM accommodates DESI BAO better, while mPT generally accommodates the supernova distances better. We therefore find mPT to be a viable alternative description of the favored late-time expansion history.

Several directions could extend this work. First, it would be useful to test whether DESI full-shape galaxy-clustering data and weak lensing add constraints on mPT beyond those from BAO, since these measurements probe structure growth and perturbations as well as the background expansion. Existing analyses find that adding full-shape information modestly tightens the $w_0w_a$CDM constraints
while leaving their qualitative preference broadly similar \cite{DESI:2024FS,Chudaykin:2026DESIFS}. The difference between the BAO and supernova fits also motivates including late-time observables that probe the expansion or growth of structure in different ways. Redshift-space distortions and weak-lensing measurements can test the growth history. These probes could help determine whether the trade-off between the
BAO and supernova fits reflects differences in the predicted expansion
history, growth of structure, or both.

Another natural extension is to include in the MCMC analysis the curvature perturbations generated by slower first-order PTs. Finite bubble statistics can produce fluctuations in the transition-completion time with a blue $k^3$ spectrum on large scales~\cite{Elor2024FiniteBubble,Koren:2025ymq,Greene:2026gnw,Ho:2026xas,Liu:2022lvz,Gouttenoire:2026qit}. These stochastic uncorrelated fluctuations begin as isocurvature and can subsequently source curvature perturbations. Applying this calculation to a dark-energy-era transition would establish whether such perturbations could affect high-multipole CMB lensing or small-scale galaxy clustering. In the rapid-transition limit assumed here, stochastic bubble effects (stochastic transition-time isocurvature fluctuations) are suppressed, so this would also require exploring transitions with a finite duration or low-$\beta/H_\star$.

Finally, it would be interesting to understand how the relative success of these different expansion histories translates into a preference among physically motivated theories of dark-sector evolution. In particular, how do late-time PTs fare against theories that realize the phantom crossing favored by $w_0w_a$CDM, either through genuine NEC violation or through an effective mechanism that circumvents its necessity? Within the space of phase-transition models, an important question is whether the transition redshifts and vacuum energy fractions favored by the data can arise naturally from the underlying microphysics. The proximity of the preferred transition epoch to the onset of dark-energy domination suggests a possible physical connection between the two.

\acknowledgments
We thank Itamar Allali and Gabriele Montefalcone for helpful discussions.
The work of SCT was supported
in part by Lilly Endowment Inc., through its support for the Indiana University Pervasive Technology Institute. The work of SK and YT was supported by the NSF Grant PHY-2412701. YT would also like to thank the host of Fermilab URA Visiting Scholar Program, supported by the URA-22-F-13 fund, the Aspen Center
for Physics (supported by NSF grant PHY-2210452), and the generous support from Tom and Carolyn Marquez Chair Fund.

\appendix

\section{Daughter-fluid equation-of-state dependence without supernovae}
\label{app:w-comparison}

\begin{figure}
    \centering
    \includegraphics[width=0.65\linewidth]{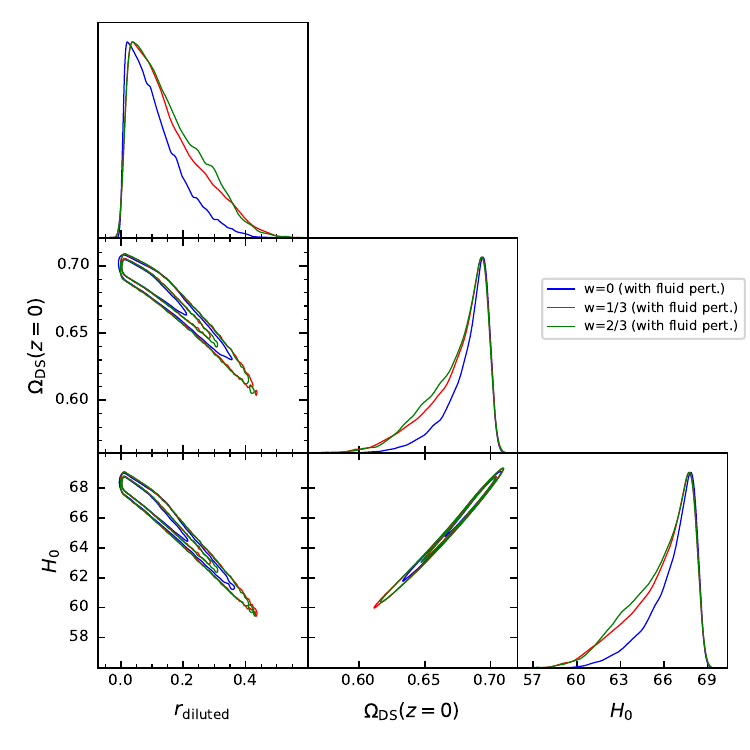}
    \caption{
    Constraints on the net diluted fraction $r_{\rm diluted}$, the
    present-day total dark-sector density $\Omega_{\rm DS}(0)$, and
    $H_0$ for daughter fluids with $w=0$ (blue), $w=1/3$ (red), and
    $w=2/3$ (green), with the supernova likelihood omitted. In contrast
    with the posteriors including Pantheon+ in
    Fig.~\ref{fig:fopt_constraints}, the three models do not yield
    nearly identical constraints in these derived quantities. This
    comparison shows that their approximate agreement depends on the
    inclusion of late-time supernova distance measurements.
    }
    \label{fig:fopt_constraints_noSN}
\end{figure}

Fig.~\ref{fig:fopt_constraints_noSN} shows the constraints on
$r_{\rm diluted}$, $\Omega_{\rm DS}(0)$, and $H_0$ when the supernova
likelihood is omitted. Unlike the corresponding posteriors with
Pantheon+ in Fig.~\ref{fig:fopt_constraints}, the three daughter-fluid models do not yield nearly identical constraints in these derived
quantities. The approximate $w$-independence found with Pantheon+ is
therefore not a general property of the model or of the parameter
$r_{\rm diluted}$; it depends on the combination of data used and how strongly is the background constrained.

At fixed $r_{\rm diluted}$, the dark-sector density above the transition is the same for all daughter fluids, but its
redshift profile below the transition depends on $w$. Supernovae
provide densely sampled relative distances over the late-time redshift range, helping to constrain this profile. Without them, the
CMB and BAO data do not provide the same dense sampling of late-time distances. Consequently, the allowed changes in $r_{\rm diluted}$ and the correlated parameters can retain a stronger dependence on the daughter-fluid equation of
state.

\section{$(z_{\rm eq},~f_{\rm DS}^{\rm eq})$ degeneracy direction}
\label{app:fds_zeq_ridge}

We construct the dashed ridge in Fig.~\ref{fig:fds_zeq_grid} from weighted posterior samples of $z_{\rm eq}$ and $\Omega_m$.

For each model, we calculate the weighted means
$\bar z_{\rm eq}$ and $\bar\Omega_m$, and fit a linear relation
\begin{equation}
    \Omega_m^{\rm ridge}(z_{\rm eq})
    =
    \bar\Omega_m
    +s_{\Omega z}(z_{\rm eq}-\bar z_{\rm eq}),
\qquad
    s_{\Omega z}
    =
    \frac{\operatorname{Cov}_w(z_{\rm eq},\Omega_m)}
         {\operatorname{Var}_w(z_{\rm eq})},
\label{eq:Om_ridge_fit}
\end{equation}
where the covariance and variance use the posterior sample weights.
We then substitute this fitted relation into the equality identity,
Eq.~(\ref{eq:fDSeq_Omegam}), to obtain the plotted curve:
\begin{equation}
    f_{\rm DS}^{\rm eq, ridge}(z_{\rm eq})
    =
    1-
    \frac{1-\Omega_m^{\rm ridge}(z_{\rm eq})}
         {\Omega_m^{\rm ridge}(z_{\rm eq})}
    (1+z_{\rm eq})^{-3}.
\label{eq:f_ridge_fit}
\end{equation}
Thus, the dashed curves in Fig.~\ref{fig:fds_zeq_grid} combine the sample-derived linear trend in $\Omega_m$ with the exact matter--dark-sector equality relation. It is a guide to the posterior ridge, rather than an independent fit to $f_{\rm DS}^{\rm eq}$.

\bibliography{latePT,newref}
\bibliographystyle{JHEP}
\end{document}